%% file: main.tex
\documentclass[
    aps,
    prd,
    reprint,
    amsmath,
    amssymb,
    nofootinbib,
    superscriptaddress
]{revtex4-2}

\input{preamble.tex}
\begin{document}

\title{Squeezing all the Information out of the Bispectrum:\\ Optimal Redshift Weighting for Primordial Non-Gaussianity}

\author{Fynn Janssen}
\email{fjanssen@caltech.edu}
\affiliation{California Institute of Technology, 1200 East California Boulevard, Pasadena, California 91125, USA}

\author{Henry {Grasshorn Gebhardt}}
\affiliation{California Institute of Technology, 1200 East California Boulevard, Pasadena, California 91125, USA}

\author{Olivier Dor\'e}
\affiliation{California Institute of Technology, 1200 East California Boulevard, Pasadena, California 91125, USA}
\affiliation{Jet Propulsion Laboratory, California Institute of Technology, Pasadena, California 91109, USA}

% ---------------------------------------------------------
% Abstract
% ---------------------------------------------------------
\input{sections/abstract}

\maketitle

\tableofcontents

% ---------------------------------------------------------
% Main Content
% ---------------------------------------------------------

\input{sections/introduction}
\input{sections/section2}
\input{sections/section3}

\input{sections/section4}
\input{sections/conclusion}

% ---------------------------------------------------------
% Acknowledgments
% ---------------------------------------------------------
\begin{acknowledgments}
We thank Yung-Ting Cheng, James Cheshire, Utkarsh Giri, Alexander Krolewski, Robin Y. Wen,  and the SPHEREx cosmology team for useful discussions and comments on the manuscript. We also thank Louis Christoph and Azadeh Moradinezhad Dizgah for support in performing a bispectrum forward-model comparison with \texttt{CosmoSIS-gClust}.\\

We acknowledge the use of Anthropic's latest Claude Opus models and OpenAI's latest ChatGPT models. The authors used the models for literature review, refining the mathematical arguments and derivations, extending them to $k$-bin-averaged optimal weights, proving the corresponding convergence of the Fisher information (presented in the appendix), and implementing the algorithm and forecasts. The manuscript was conceived by the authors, while the models served to refine the scientific arguments and improve the overall quality of the manuscript. The authors take full responsibility for the content of this manuscript.
\\

We acknowledge support from the SPHEREx project under a contract from the NASA/Goddard Space Flight Center to the California Institute of Technology (80GSFC18C0011). Part of this work was done at Jet Propulsion Laboratory, California Institute of Technology, under a contract with the National Aeronautics and Space Administration.\\
\end{acknowledgments}

% ---------------------------------------------------------
% Appendices
% ---------------------------------------------------------
\appendix
\input{appendices/appendixA.tex}

\input{appendices/appendixB.tex}
\input{appendices/appendixC.tex}

% ---------------------------------------------------------
% References
% ---------------------------------------------------------
\bibliography{references}

\end{document}

%% file: preamble.tex
\usepackage[utf8]{inputenc}
\usepackage[T1]{fontenc}
\usepackage{lmodern}

\usepackage{booktabs}
\usepackage{graphicx}
\usepackage{dcolumn}
\usepackage{bm}
\usepackage{mathtools}
\usepackage{physics}
\usepackage{xcolor}
\usepackage{hyperref}
\usepackage{etoolbox}
\usepackage{xfp}
\usepackage{pgf}

\newcommand{\Secref}[1]{\hyperref[#1]{Section~\ref*{#1}}}
\newcommand{\Appref}[1]{\hyperref[#1]{Appendix~\ref*{#1}}}
\newcommand{\Eqref}[1]{\hyperref[#1]{Equation~(\ref*{#1})}}
\newcommand{\Tabref}[1]{\hyperref[#1]{Table~\ref*{#1}}}
\newcommand{\Figref}[1]{\hyperref[#1]{Figure~\ref*{#1}}}

\newbool{eqreffirst}
\newcommand{\Eqrefone}[1]{%
  \ifbool{eqreffirst}{\boolfalse{eqreffirst}}{,\space}%
  \hyperref[#1]{\ref*{#1}}%
}
\newcommand{\Eqsref}[1]{%
  Equations~{\booltrue{eqreffirst}(\forcsvlist{\Eqrefone}{#1})}%
}

\newbool{figreffirst}
\newcommand{\Figrefone}[1]{%
  \ifbool{figreffirst}{\boolfalse{figreffirst}}{,\space}%
  \hyperref[#1]{\ref*{#1}}%
}
\newcommand{\Figsref}[1]{%
  Figures~{\booltrue{figreffirst}(\forcsvlist{\Figrefone}{#1})}%
}
\newbool{apreffirst}
\newcommand{\Apprefone}[1]{%
  \ifbool{apreffirst}{\boolfalse{apreffirst}}{,\space}%
  \hyperref[#1]{\ref*{#1}}%
}

\newcommand{\cB}{\mathcal{B}}
\newcommand{\cC}{\mathcal{C}}
\newcommand{\cF}{\mathcal{F}}

\newcommand{\cG}{\mathcal{G}}

\newcommand{\cL}{\mathcal{L}}
\newcommand{\cM}{\mathcal{M}}
\newcommand{\cO}{\mathcal{O}}
\newcommand{\cP}{\mathcal{P}}
\newcommand{\cS}{\mathcal{S}}
\newcommand{\cT}{\mathcal{T}}

\newcommand{\cZ}{\mathcal{Z}}

\newcommand{\vk}{\mathbf{k}}

\newcommand{\vq}{\mathbf{q}}
\newcommand{\vs}{\mathbf{s}}

\newcommand{\vx}{\mathbf{x}}

\newcommand{\vkx}{\vk \cdot \vx}

\newcommand{\Bhat}{\hat{B}}

\newcommand{\Plin}{P_\mathrm{lin}}

\newcommand{\Omell}{\Omega_\ell}

\newcommand{\fNL}{f_\mathrm{NL}}
\newcommand{\bphi}{b_\phi}
\newcommand{\bphidelta}{b_{\phi\delta}}
\newcommand{\nbar}{\bar{n}}
\newcommand{\nhat}{\mathbf{\hat{n}}}
\newcommand{\Mpch}{\mathrm{Mpc}/h}
\newcommand{\hMpc}{h/\mathrm{Mpc}}

\newcommand{\kmin}{k_\mathrm{min}}
\newcommand{\kmax}{k_\mathrm{max}}
\newcommand{\kref}{k_\mathrm{ref}}

\newcommand{\gbone}{\gamma_{b_1}}
\newcommand{\gnbar}{\gamma_{\nbar}}

\newcommand{\round}[2]{\pgfmathprintnumber[fixed, fixed zerofill, precision=#2]{#1}}
\newcommand{\nroundsigma}{2}
\newcommand{\nroundgain}{0}

\newcommand{\PSMsigmafnlFKP}{7.11953}
\newcommand{\PSMsigmafnlPerBinOpt}{5.93803}

\newcommand{\PSMsigmafnlBinAvOptDiag}{5.93818}

\newcommand{\PSMperBingainOverFKP}{%
  \fpeval{round(100*(1-\PSMsigmafnlPerBinOpt/\PSMsigmafnlFKP), \nroundgain)}%
}
\newcommand{\PSMbinAvgainOverFKP}{%
  \fpeval{round(100*(1-\PSMsigmafnlBinAvOptDiag/\PSMsigmafnlFKP), \nroundgain)}%
}

\newcommand{\BSMsigmafnlFKP}{10.66958}
\newcommand{\BSMsigmafnlPerBinOpt}{7.41998}

\newcommand{\BSMsigmafnlBinAvOptDiag}{7.56247}

\newcommand{\BSMperBingainOverFKP}{%
  \fpeval{round(100*(1-\BSMsigmafnlPerBinOpt/\BSMsigmafnlFKP), \nroundgain)}%
}
\newcommand{\BSMbinAvgainOverFKP}{%
  \fpeval{round(100*(1-\BSMsigmafnlBinAvOptDiag/\BSMsigmafnlFKP), \nroundgain)}%
}
\newcommand{\orderedrange}[2]{%
  \ifnum#1=#2\relax
    #1%
  \else
    \ifnum#1<#2\relax
      #1-#2%
    \else
      #2-#1%
    \fi
  \fi
}

\newcommand{\BSMbinAvgainOverFKPUNIVERSALITYONE}{19}

\newcommand{\BSMbinAvgainOverFKPUNIVERSALITYMAXIMUM}{96}

\newcommand{\NFisher}{41} % number of total Fisher forecasts per plot (grid 40, baseline + 1)

\newcommand{\gapPSMoptBSMfkp}{%
  \fpeval{round(100*(\BSMsigmafnlFKP/\PSMsigmafnlBinAvOptDiag - 1), \nroundgain)}%
}
\newcommand{\gapPSMoptBSMopt}{%
  \fpeval{round(100*(\BSMsigmafnlPerBinOpt/\PSMsigmafnlBinAvOptDiag - 1), \nroundgain)}%
}

\newcommand{\sigmafnlPSMfkpBSMfkp}{5.8167}
\newcommand{\sigmafnlPSMoptBSMfkp}{5.0818}
\newcommand{\sigmafnlPSMoptBSMopt}{4.5830}

\newcommand{\GainPBfkpfkpTOoptopt}{%
  \fpeval{round(100*(1-\sigmafnlPSMoptBSMopt/\sigmafnlPSMfkpBSMfkp), \nroundgain)}%
}
\newcommand{\GainPBoptfkpTOoptopt}{%
  \fpeval{round(100*(1-\sigmafnlPSMoptBSMopt/\sigmafnlPSMoptBSMfkp), \nroundgain)}%
}

%% file: sections/abstract.tex
\begin{abstract}
    Measuring local primordial non-Gaussianity (PNG) through the distribution of galaxies is an invaluable tool to constrain classes of inflationary models. As the signal is very weak, one must be careful when constructing estimators for summary statistics. Suboptimal data compression potentially loses parts of the signal. In this paper, we derive, for the first time, optimal redshift weights for the galaxy bispectrum multipoles to constrain local PNG. The same framework structurally recovers the well-known optimal weights for the galaxy power spectrum multipoles. We assume Gaussian covariances and employ the plane-parallel and distant-observer approximations to obtain analytically tractable results. We perform Fisher forecasts for a DESI-like survey, varying $\fNL$ and a redshift-independent offset in the linear bias $\Delta b_1$ for the power spectrum, and additionally the second-order bias offsets $\Delta b_2$ and $\Delta b_{\cG_2}$ for the bispectrum. We find a $\orderedrange{\PSMperBingainOverFKP}{\PSMbinAvgainOverFKP} \%$ and $\orderedrange{\BSMbinAvgainOverFKP}{\BSMperBingainOverFKP}\%$ reduction in the marginalized standard deviation $\sigma_{\fNL}$ compared to standard FKP weights for the power spectrum and bispectrum, respectively. We further examine how the gain in $\sigma_{\fNL}$ varies for samples with different bias parameters and number densities. 
    Optimal redshift weighting for the bispectrum substantially narrows the gap between the power spectrum and bispectrum, bringing the bispectrum closer to being a standalone probe of local PNG.
\end{abstract}

%% file: sections/introduction.tex
\section{Introduction} \label{sec:intro}
The earliest instances of the Universe are best described by a period called inflation, first proposed in the 1980s \cite{inflation_guth}. Inflation delivers crucial explanations for a range of cosmological observations. For example, it provides solutions to the flatness and horizon problems, it predicts an almost scale-invariant power spectrum of the curvature perturbation, and it explains how tiny quantum fluctuations seed the anisotropies we observe today in the Cosmic Microwave Background (CMB) or in the distribution of galaxies in the Large Scale Structure of the Universe (LSS). While some properties of inflation are well constrained, such as the amplitude of primordial fluctuations or the tilt of the primordial power spectrum, others are less well constrained, offering opportunities to learn about the early Universe \cite{Planck2018_V, Planck2018_VI, Planck2018_IX, Planck2018_X, louis2025atacamacosmologytelescopedr6, ScienceWhite2019PNG, Seljak97_CMB_Bmodes, litebird_Bmode}. In this paper, we are particularly interested in the non-Gaussian deviations from the purely Gaussian initial conditions. During inflation, non-linear evolution of the inflaton can generate non-Gaussian contributions, called primordial non-Gaussianity (PNG) \cite{Bartolo_2004}. Different inflationary models can generate different shapes and amplitudes of PNG \cite{Chen_2010}. A shape of particular interest is the local type of PNG, parametrized by
\begin{equation}
    \phi(\vx) = \phi_G(\vx) + \fNL^\mathrm{loc} \left[ \phi_G^2(\vx) - \left< \phi_G^2(\vx) \right> \right] + O(\phi_G^3),
\end{equation}
where $\phi$ is the Bardeen potential \cite{Bardeen1980}, $\phi_G$ is an auxiliary Gaussian field, and $\fNL^\mathrm{loc}$ characterizes the amplitude of the non-Gaussian perturbations. For the remainder of this paper, we refer to local PNG with $\fNL$. This type of PNG is especially interesting as it can be used to distinguish between classes of inflationary models. Single field models generally predict $\fNL \ll 1$ \cite{Maldacena_2003, Paolo_Creminelli_2004, Cabass_2017}, while multi-field inflationary models predict larger non-Gaussianities of order $\fNL \gtrsim 1$ \cite{Senatore_2012, alvarez2014testinginflationlargescale}. Thus, $\sigma_{\fNL} \sim O(1)$ is required to conclude whether single- or multi-field inflationary models are more favorable. \\

The best current constraints on local PNG come from CMB observations by the \textit{Planck} satellite, which found $\fNL = -0.9 \pm 5.1$ \cite{Planck2018_IX}. However, due to cosmic variance limitations, it is expected that the CMB will not be able to achieve much tighter constraints in the future \cite{Ade_2019}. To obtain more accurate PNG measurements, the LSS offers an exciting avenue. Current galaxy surveys such as DESI \cite{Adame_2025}, Euclid \cite{Euclid_mission}, or SPHEREx \cite{Bock_2026} observe increasingly large volumes to extract the PNG signal and to ultimately achieve $\sigma_{\fNL} \sim O(1)$. The current best LSS constraints on $\fNL$ are obtained with the DESI DR1 dataset \cite{desicollaboration2026datarelease1dark}. The official DESI DR1 analysis reports $\fNL = -3.6^{+9.0}_{-9.1}$ using the Quasar (QSO) and Luminous Red Galaxy (LRG) samples, performing a power spectrum-only analysis \cite{chaussidon2025constrainingprimordialnongaussianitydesi}. A re-analysis of the DR1 data, additionally including the bispectrum multipoles, yields $\fNL=-0.1 \pm 7.4$ \cite{chudaykin2025reanalyzingdesidr13}. These results are already competitive with the CMB, and we expect that galaxy surveys will surpass the CMB limits in the future.\\

In both analyses, most of the constraining power is coming from the QSO-all sample, which ranges from $0.8<z<3.1$, extending the regular QSO sample, which is limited to $z<2.1$. To preserve the PNG signal that lives at the largest scales, the sample was analyzed in a single, large redshift bin. When a sample is split into several bins, the largest modes along the line-of-sight are lost. These are crucial, as the PNG signal is strongest on large scales. Generally speaking, no information is lost if all cross-correlations between the redshift bins are considered. However, this would raise several challenges, including more complex modeling and a substantially larger data vector, and is therefore not common practice in cosmological data analysis. \\

A different approach to resolve this issue is to employ \textit{optimal weighting}, which preserves the redshift evolution information within a single, broad bin. In this approach, each galaxy is assigned a statistically motivated weight that depends on the underlying redshift evolution. In a cosmological context, this was first demonstrated by \cite{Zhu_2015}, who applied optimal weights to the BAO measurement. Later, this approach was extended to PNG \cite{Mueller_2018, Castorina_2019}, and is now a standard tool in LSS power spectrum analyses
\cite{cagliari2023optimalconstraintsprimordialnongaussianity, chaussidon2025constrainingprimordialnongaussianitydesi, chudaykin2025reanalyzingdesidr13, Cagliari_2025, Castorina_2019}.
However, optimal weights for higher-order statistics such as the bispectrum have not been developed. Therefore, the Feldman, Kaiser, and Peacock (FKP) weights \cite{Feldman_1994} are commonly used in bispectrum analyses, which only account for redshift-dependent variance 
\cite{Cagliari_2025, duan2026predictingprimordialnongaussianitymeasurements}. As is understood for the power spectrum case, FKP weights do not take the redshift evolution of the PNG signal into account, potentially losing important contributions. \\

In this paper, we derive a weighting scheme for the galaxy bispectrum multipoles to optimally measure PNG, while recovering the known optimal weights for the power spectrum. To achieve this, we maximize the Fisher information of $\fNL$ with respect to the weights. This is a functional optimization problem, inspired by the derivation of the FKP weights.\\

The paper is organized as follows. In \Secref{sec:2-theory-bg}, we provide the theoretical background on PNG and derive weighted theory predictions for the power spectrum and bispectrum on the light cone, along with their covariances. In \Secref{sec:3-opt-weights}, we introduce convenient notation to then simultaneously derive the optimal weights for the power spectrum and bispectrum. In \Secref{sec:4-fisher}, we perform Fisher forecasts using a DESI-like setup to estimate the gain of optimal weights over FKP weights, and we study how the gain is affected by different number densities and galaxy biases. Finally, we conclude in \Secref{sec:conclusion}.

%% file: sections/section2.tex
\section{Theoretical modeling}\label{sec:2-theory-bg}
In this section, we describe the theoretical framework necessary to derive the optimal weights. This consists of three parts. The first part is the perturbative description of the galaxy density contrast $\delta_g$ in the presence of local PNG. In the second and third parts, we derive the weighted theoretical predictions of the considered observables, power spectrum and bispectrum, and their weighted covariances. Starting from the estimator, we construct all relevant weighted quantities in a consistent manner. To obtain analytically feasible expressions, we assume Gaussian covariances and use the plane-parallel approximation, allowing us to express the results as radial integrals that account for weighting along the light cone.

\subsection{Local Primordial non-Gaussianity}
Primordial non-Gaussianity arises from the non-linear evolution of the inflaton during inflation. In particular, comparably strong signatures of the local shape of non-Gaussianity, $\fNL \sim O(1)$, can naturally arise in multi-field models \cite{Senatore_2012, alvarez2014testinginflationlargescale}. Two distinct features in the galaxy distribution of our Universe allow us to observe these small non-Gaussian deviations. First, PNG generates a non-zero primordial bispectrum, contributing to the leading-order galaxy bispectrum. Second, PNG modifies the effective field theory description of galaxy bias. To obtain a self-consistent, renormalizable model, the bias expansion must include operators arising in the presence of PNG. The expansion up to second order in perturbation theory and linear in $\fNL$ is given by
\begin{align}
    \delta_g(\vx, z) =&\ b_1 \delta(\vx, z) + \frac{b_2}{2} \delta^2(\vx, z) + b_{\cG_2} \cG_2(\vx, z)  \notag \\
    &+ \bphi \fNL \phi(\vq) + \bphidelta \fNL \delta(\vx, z) \phi(\vq), \label{eq:delta_g}
\end{align}
where $\phi(\vq)$ is the primordial potential evaluated at Lagrangian position $\vq$  \cite{Assassi_2015, Desjacques_2018}. The primordial potential and the matter overdensity during the matter-dominated era are related in Fourier space via
\begin{align}
    \delta(\vk, z) &= \cM(k, z)\, \phi(\vk), \\[4pt]
    \cM(k, z) &= \frac{2 c^2 k^2 T(k) D(z)}{3 \Omega_m H_0^2}.
\end{align}
Here, $T(k)$ is the matter transfer function and $D(z)$ is the linear growth factor normalized to $(1+z)^{-1}$ during matter domination. \\

Moreover, in \Eqref{eq:delta_g}, $\cG_2(\vx, z) = (\partial_i \partial_j \Phi)(\partial_i \partial_j \Phi) - (\Delta\Phi)^2$ is the Galileon operator, where $\Phi$ is the rescaled gravitational potential \cite{Assassi_2014, euclidcollaboration2026euclidpreparationgalaxypower, chudaykin2026reanalyzingdesidr11}. The matter density contrast $\delta$ is then related to the rescaled gravitational potential through the Poisson equation $\Delta \Phi = \delta$.  \\

Another commonly used bias convention replaces $\cG_2$ with $\cS^2=\cS_{ij}\cS^{ij}$, where $\cS_{ij}(\vx, z)= (\partial_i \partial_j/\Delta - \delta_{ij}/3) \delta(\vx, z)$ is the traceless tidal tensor \cite{Baldauf_2012, Cagliari_2025, duan2026predictingprimordialnongaussianitymeasurements}. While these bases are equivalent, the bias parameters are different. Explicitly, the bias expansion in this basis reads
\begin{align}
    \delta_g(\vx, z) =&\ \tilde{b}_1 \delta(\vx, z) + \frac{\tilde{b}_2}{2} \delta^2(\vx, z) + \tilde{b}_{s^2} \cS^2(\vx, z) \notag \\
    &+ \bphi \fNL \phi(\vq) + \bphidelta \fNL \delta(\vx, z) \phi(\vq), \label{eq:delta_g_with_S2}
\end{align}
with $\cS^2 = \cG_2 + 2/3\ \delta^2$. Thus, the bias parameters are related via
\begin{align}
    b_1 = \tilde{b}_1, \qquad 
    b_2 = \tilde{b}_2 + \frac{4}{3}\tilde{b}_{s^2}, \qquad
    b_{\cG2} = \tilde{b}_{s^2}. \label{eq:bias_relations}
\end{align}
We use these relations in \Secref{sec:4-fisher}, when employing the simulation fit for $\tilde{b}_2$ and the coevolution relation for $\tilde{b}_{s^2}$.\\

Lastly, we deliberately exclude the stochastic contributions, as we derive them later in this section directly from the estimator.\\

Together with the general solution for the equations of motion for the matter density $\delta$, we obtain the galaxy density contrast in Fourier space
\begin{align}
    \delta_g(\vk, z) 
    =& 
    \sum_{n \geq 1} \left[ \prod_{i=1}^n \int_{\vq_i}\! \delta^{(1)}(\vq_i, z) \right] \notag \\
    &\times (2\pi)^3 \delta_D \Big( \vk - \sum_i \vq_i \Big) \cZ_n(\vq_1, \ldots, \vq_n, z),
    \label{eq:delta_g_gen_sol}
\end{align}
where the redshift space kernels up to second order are given by \cite{euclidcollaboration2026euclidpreparationtestingmultifield}
\begin{align}
    \cZ_1(&\vk_1) = b_1 + f \mu_1^2 + \bphi \fNL \cM^{-1}(k_1, z), \\[6pt]
    \cZ_2(&\vk_1,\vk_2,z) \notag \\[2pt]
    =&\ \frac{b_2}{2} + b_{\cG_2}\,\cG_2(\vk_1,\vk_2) + b_1 F_2(\vk_1,\vk_2) + f\,\mu_3^2 G_2(\vk_1,\vk_2) \notag \\[2pt]
    &- \frac{1}{2} f\,\mu_3 k_3 \left[ \frac{\mu_1}{k_1} \cZ_1(\vk_2, z) + \frac{\mu_2}{k_2} \cZ_1(\vk_1,z) \right] \notag \\[2pt]
    &+ \frac{1}{2} \bphi \fNL \left[ \frac{k_1}{k_2}\cM^{-1}(k_1, z) + \frac{k_2}{k_1}\cM^{-1}(k_2,z) \right]\mu_{12} \notag \\[2pt]
    &+ \frac{1}{2} \bphidelta \fNL \left[ \cM^{-1}(k_1, z) + \cM^{-1}(k_2, z) \right].
\end{align}
Here, we define $\mu_i \equiv \hat{\vk}_i \cdot \nhat$ and statistical homogeneity imposes triangle closure $\vk_1 + \vk_2 + \vk_3 =0$. Moreover, the Galileon, matter-density, and velocity-divergence kernels read
\begin{align}
    \cG_2(\vk_1,\vk_2) &= \mu_{12}^2 - 1, \\[4pt]
    F_2(\vk_1,\vk_2) &= \frac{5}{7} + \frac{1}{2} \left( \frac{k_1}{k_2} + \frac{k_2}{k_1} \right)\mu_{12} + \frac{2}{7}\mu_{12}^2, \\[4pt]
    G_2(\vk_1,\vk_2) &= \frac{3}{7} + \frac{1}{2} \left( \frac{k_1}{k_2} + \frac{k_2}{k_1} \right)\mu_{12} + \frac{4}{7}\mu_{12}^2,
\end{align}
with $\mu_{12} \equiv \hat{\vk}_1 \cdot \hat{\vk}_2$. For clarity, we drop the explicit redshift dependence of the bias parameters. Note that PNG already contributes at leading order in perturbation theory in $\cZ_1$, giving rise to the scale-dependent bias in the galaxy power spectrum. Since $\cM^{-1}(k) \propto k^{-2}\, T^{-1}(k) $, the PNG signature is specifically prominent on large scales.\\

Moreover, in \Eqref{eq:delta_g_gen_sol}, $\delta^{(1)}$ is the linear matter density contrast. In the presence of PNG, $\delta^{(1)}$ is not only characterized by its two-point function $\langle \delta^{(1)}(\vk, z) \delta^{(1)}(\vk^\prime, z)\rangle^\prime = \Plin(k, z)$, but also through its three-point function
\begin{align}
    \langle \delta^{(1)}&(\vk_1, z) \delta^{(1)}(\vk_2, z) \delta^{(1)}(\vk_3, z)\rangle^\prime \notag \\[5pt]
    \equiv&\ 
    B_m(k_1, k_2, k_3, z) \notag \\[3pt]
   =&\ 2 \fNL \frac{\cM(k_3, z)}{\cM(k_1, z) \cM(k_2, z)} \Plin(k_1, z) \Plin(k_2, z) \notag \\ 
   &+ 2\ \mathrm{perm.}, \label{eq:B_prim}
\end{align}
where $B_m$ is the primordial matter bispectrum \cite{Bharadwaj_2020}. The prime $\langle . \rangle ^\prime$ denotes the correlation function that is stripped of the momentum-conserving Dirac-$\delta_D$ function and the factor $(2\pi)^3$.

\subsection{Power Spectrum}
To derive the theoretical prediction for the galaxy power spectrum on the light cone, we begin with the galaxy fluctuation field
\begin{equation}
    F(x) = n_g(\vx) - \alpha\, n_s(\vx),
\end{equation}
where $n_g(\vx)$ is the observed galaxy number density field and $n_s(\vx)$ are the randoms on the same window and with the same systematics as the observed field. The randoms do not contain any clustering signal and are uncorrelated, in the absence of systematics. The parameter $\alpha$ accounts for the differences in the mean $\alpha = \langle n_g\rangle / \langle n_s \rangle$, such that the contrast has zero mean by construction $\langle F\rangle = 0$. Since we are only interested in deriving weights, we set $\alpha=0$ in the final results of the theory predictions and their covariances, while keeping non-zero values for intermediate steps. \\

At leading order, the statistical properties of these fields are described by
\begin{align}
	\left< n_g(\vx_1) n_g(\vx_2)\right> 
    =&\ \nbar_1 \nbar_2 \left[ 1 + \xi_{12}\right] + \nbar_1\delta_D^{12}, \label{eq:corr_func}\\[6pt]
	\left< n_s(\vx_1) n_s(\vx_2)\right> 
    =&\ \alpha^{-2}\, \nbar_1 \nbar_2 + \alpha^{-1}\, \nbar_1 \delta_D^{12},  \\[6pt]
	\left< n_g(\vx_1) n_s(\vx_2)\right>
    =&\ \alpha^{-1}\, \nbar_1 \nbar_2,
\end{align}
where we used the notations $\nbar_i = \nbar(z_i)$, $\xi_{12}=\xi(\vx_1, \vx_2)$, and $\delta_D^{12}=\delta_D(\vx_1 - \vx_2)$ for clarity. \Eqref{eq:corr_func} defines the real space two-point correlation function $\xi(\vx_1, \vx_2)$ \cite{Feldman_1994, Yamamoto_2006}. It is convenient to consider the coordinate transformation $(\vx_1, \vx_2) \rightarrow (\vs, \vx)$, where $\vs\equiv\vx_1 - \vx_2$ is the separation vector of two galaxies and $\vx \equiv (\vx_1 + \vx_2)/2$ is their midpoint position vector. Then, in Fourier space, the galaxy power spectrum is defined as $P_g(\vk, z) \equiv \int\! d^3\vs\ e^{-i\vk \vs} \xi(\vs, \vx)$ \cite{Scoccimarro_2015, Noorikuhani_2023}. \\

Following \cite{Castorina_2019, Cagliari_2025}, the power spectrum estimator is defined as
\begin{align}
	\hat{P}_\ell(k) 
	\equiv \frac{2 \ell + 1}{I^P_\ell} \int\! \frac{d\Omega_k}{4\pi}\ \left[ \tilde{F}^*(\vk) F_\ell(\vk) - S_\ell\right], \label{eq:P_est}
\end{align}
which is a cross-correlation between two fields
\begin{align}
    \tilde{F}(\vk) &\equiv \int\! d^3\vx\ \tilde{w}(z) F(\vx)  e^{-i\vkx}, \label{eq:F_tilde}\\[4pt]
	F_\ell(\vk) &\equiv \int\! d^3\vx\ w_\ell(z) F(\vx) \cL_\ell(\hat{\vk}\cdot \hat{\vx}) e^{-i\vkx} \notag \\
	&\approx \cL_\ell(\mu) \int\! d^3\vx\ w_\ell(z) F(\vx)  e^{-i\vkx}. \label{eq:Fell}
\end{align}
In the third line, we use the plane-parallel approximation by fixing the line-of-sight (LOS) vector $\nhat$ and defining $\mu \equiv \hat{\vk} \cdot \nhat$. Moreover, we introduce the redshift-dependent weights $\tilde{w}(z)$ and the multipole weights $w_\ell(z)$ applied to each galaxy at a given redshift. We neglect the effect of an anisotropic survey window and therefore assume the weights are angle-independent.\\

We note that the optimal power spectrum estimator is a cross-correlation between the fields $\tilde{F}$ and $F_\ell$, whereas the standard Yamamoto estimator correlates $F_0$ and $F_\ell$ \cite{Yamamoto_2006, Beutler_2014, Castorina_2019}. We explain the reason for this distinction later in this subsection.\\

Moreover, in \Eqref{eq:P_est}, we subtract the shot noise from the data arising from the discrete sampling of the underlying smooth density field. The shot noise is given by $S_\ell = (1+\alpha) \cL_\ell(\mu) \int\! d^3\vx\ \nbar(z) \tilde{w}(z) w_\ell(z)$, which only contributes to the monopole. Furthermore, the normalizing constant reads $I^P_\ell = \int\! d^3\vx\ \nbar^2(z) \tilde{w}(z) w_\ell(z)$, also known as $I_{22}$ in the literature \cite{Matarrese_1997, Zhao_2021}. \\

Finally, we define the theoretical prediction for the power spectrum on the light cone as $\cP_\ell(k) \equiv \langle \hat{P}_\ell(k) \rangle$, making the estimator unbiased by construction. After some lines of calculation, in the plane-parallel limit with a fixed line-of-sight, and the distant-observer approximation $\vx_1 \approx \vx_2$ \cite{Yamamoto_2006}, we obtain
\begin{align}
    \cP_\ell(k) = \frac{1}{I^P_\ell} \int\! d^3\vx\ \nbar^2(z)\, \tilde{w}(z) w_\ell(z)\, P_\ell(k, z), \label{eq:psm_weighted_ini}
\end{align}
where we define the galaxy power spectrum multipoles
\begin{align}
    P_\ell(k, z) &\equiv (2\ell + 1)\int\! \frac{d \Omega_k}{4 \pi}\ \cL_\ell(\mu) P_g(\vk, z), \label{eq:Pell}\\[4pt]
    P_g(\vk, z) &= \cZ_1^2(\vk, z) \Plin(k, z), \label{eq:Pg}
\end{align}
restricting the theory modeling to the leading order in perturbation theory. We note that there are no shot noise contributions in \Eqsref{eq:Pell, eq:Pg}, as we subtracted these in the estimator in \Eqref{eq:P_est}.\\

In \Eqref{eq:psm_weighted_ini}, the two weights of the different fields, $\tilde{w}$ and $w_\ell$, appear as a product in the plane-parallel approximation. Since this product can be negative in general, we cross-correlate two distinct fields rather than the same field on both sides \cite{Castorina_2019}, as in the Yamamoto estimator. If we replaced the field $\tilde{F}$ with $F_0$, the monopole power spectrum would be weighted by $w_0^2$. For real-valued weights $w_\ell \in \mathbb{R}$, this product cannot be negative. Negative weighting is particularly important if the $\fNL$ signal in the power spectrum contains both positive and negative contributions. Without proper weights, these contributions partially cancel when computing the integral in \Eqref{eq:psm_weighted_ini}, resulting in a loss of information. We elaborate on this in \Secref{sec:sample_dependence}. \\

For the remainder of this paper, we adopt a much more convenient notation for the weights
\begin{equation}
    \Omega^P_\ell(z) \equiv \nbar^2(z)\, \tilde{w}(z)\, w_\ell(z), \label{eq:Omega_P}
\end{equation}
such that the theory prediction reads
\begin{align}
    \cP_\ell(k) = \frac{\int\! d^3\vx\ \Omega^P_\ell(z)\, P_\ell(k, z)}{\int\! d^3\vx\ \Omega^P_\ell(z)} \label{eq:psm_weighted}. 
\end{align}
We find that the power spectrum on the light cone in the plane-parallel approximation is a weighted average of the power spectrum multipoles $P_\ell(k, z)$ with weights $\Omega^P_\ell(z)\in \mathbb{R}$. Moreover, the normalization $I^P_\ell = \int\! d^3\vx\ \Omega^P_\ell(z)$ is defined so that the power spectrum remains unchanged if it were redshift-independent. \\

The last ingredient to derive the weights $\Omell$ is the discretized covariance matrix
\begin{align}
	\mathrm{Cov}\left[ \hat{P}_\ell(k), \hat{P}_{\ell^\prime}(k^\prime) \right] 
	&= \langle \hat{P}_\ell(k) \hat{P}_{\ell^\prime}(k^\prime)\rangle - \langle \hat{P}_\ell(k)\rangle \langle\hat{P}_{\ell^\prime}(k^\prime)\rangle \notag \\[6pt]
    &\equiv \delta^K_{kk^\prime} \cC^P_{\ell \ell^\prime}(k),
\end{align}
In the plane-parallel approximation, without a survey window function, no $k$-mixing occurs, so the covariance matrix remains diagonal in $k$. The derivation is outlined in \Appref{ap:cov_psm}, yielding
\begin{align}
    \cC^P_{\ell \ell^\prime}(k) 
    =&\ \frac{1}{I^P_\ell I^P_{\ell^\prime}}
    \int\! d^3\vx\ \Omega^P_\ell(z) \Omega^P_{\ell^\prime}(z)\, C^P_{\ell \ell^\prime} (k, z), \label{eq:psm_cov_weighted} \\[6pt]
    C^P_{\ell \ell^\prime} (k, z) 
    \equiv&\ 2 (2\ell + 1) (2\ell^\prime + 1) \lambda_k\, \notag \\[2pt]
    &\times \int\! \frac{d\Omega_{k}}{4\pi} \left[ P_g(\vk, z) + \frac{1}{\nbar(z)}\right]^2 
    \cL_\ell(\mu) \cL_{\ell^\prime}(\mu), \label{eq:psm_cov}
\end{align}
where $\lambda_k =(2\pi)^3/4\pi k^2 dk$ contributes to the mode counting \cite{Wadekar_2020, Zhao_2018, Blake_2018}.

\subsection{Bispectrum}
For the bispectrum, we follow the same procedure as for the power spectrum. First, the bispectrum estimator is inspired by \cite{Castorina_2019, Scoccimarro_2015} and defined as
\begin{align}
	\hat{B}_\ell(\cT) \equiv \frac{2 \ell + 1}{I^B_\ell} \int\! \frac{d\Omega_1}{4 \pi} \int\! \frac{d\phi_{12}}{2 \pi} F_\ell(\vk_1) \tilde{F}(\vk_2) \tilde{F}(\vk_3), \label{eq:B_est}
\end{align}
which cross-correlates two copies of $\tilde{F}$ with $F_\ell$ defined in \Eqsref{eq:F_tilde, eq:Fell}. Similar to the power spectrum case, we need to introduce the auxiliary field $\tilde{F}(\vx)$. As we find later, the corresponding bispectrum weights read $\Omega_\ell^B(z) = \nbar^3(z) \tilde{w}^2(z) w_\ell(z)$.\footnote{Despite the same notation, the fluctuation field weights $w_\ell$ and $\tilde{w}$ are different for the power spectrum and bispectrum.} If we used $F_0$ instead of $\tilde{F}$, the weights would be given by $\Omega_\ell^B(z) = \nbar^3(z) w_0^2(z) w_\ell(z)$, which can lead to ill-defined multipole weights. Explicitly, the quadrupole weight is $w_2 = \Omega_2/\nbar^3w_0^2$, which diverges at redshifts where the monopole weight is zero. In contrast, the weights $\Omega_\ell^B(z) = \nbar^3(z) \tilde{w}^2(z) w_\ell(z)$ ensure that the field-level weights $w_\ell, \tilde{w} \in \mathbb{R}$ remain smooth functions of redshift. \\

Furthermore, the bispectrum estimator is a function of ordered triangles $\cT=(k_1, k_2, k_3)$ with $k_1 \geq k_2 \geq k_3$. Before imposing any constraints, the three wavevectors $\vk_1$, $\vk_2$, and $\vk_3$ contain nine degrees of freedom (dof). Triangle closure $\vk_1 + \vk_2 + \vk_3 = 0$ provides three constraints and reduces the number of independent dof to six. Three further dof describe the orientation of the triangle and are integrated over, leaving the three side lengths $(k_1, k_2, k_3)$ that specify the triangle $\cT$. To parameterize the three angles, we choose a coordinate system in which $\nhat$ lies along its $z$-axis. Therefore, $d\Omega_1 = d\mu_1 d\phi_1$ is the angular measure of the polar and azimuthal angles of $\hat{\vk}_1$ with respect to $\nhat$. The direction $\hat{\vk}_2$ is then characterized by its polar angle $\theta_{12}$ and azimuthal angle $\phi_{12}$ about $\hat{\vk}_1$. The polar angle is fixed by triangle closure $\cos (\theta_{12})=\hat{\vk}_1 \cdot \hat{\vk}_2 = (k_3^2 - k_1^2 - k_2^2)/2k_1k_2$. \\

Finally, the normalization constant $I^B_\ell$ is defined similarly to the power spectrum and given by $I^B_\ell = \int\! d^3\vx\ \nbar^3(z) \tilde{w}^2(z) w_\ell(z)$. In the literature it is frequently referred to as $I_{33}$ \cite{Matarrese_1997, Zhao_2021}.\\

The corresponding weighted, unbiased theory prediction on the light cone is given by $\cB_\ell(\cT) \equiv \langle \hat{B}_\ell(\cT)  \rangle$. The three-point signal is given by \cite{Scoccimarro_2001, Philcox_2021}
\begin{align}
	\langle F_1 F_2 F_3 \rangle
	&=
	\nbar_1\nbar_2\nbar_3\,\zeta_{123} \notag \\[2pt]
	&\quad + \left[\,\delta_D^{12}\,\nbar_1\nbar_3\,\xi_{13}
             + 2\ \mathrm{perm.}\right] \notag \\[2pt]
	&\quad + (1-\alpha^{2})\,\nbar_1\,\delta_D^{12}\delta_D^{13} \label{eq:FFF_mean},
\end{align}
where we used the same shorthand notation as for the power spectrum case for the indices corresponding to $\vx_1$, $\vx_2$, and $\vx_3$. This equation defines the three-point correlation function in configuration space $\zeta(\vx_1, \vx_2, \vx_3)$. Similarly to the power spectrum, the Fourier space bispectrum is defined as $B(\cT, \mu_1, \phi_{12}, z) \equiv \int\! d^3\vs_{13}\int\! d^3\vs_{23}\ e^{-i\vk_1 \vs_{13 } - i\vk_2 \vs_{23 }}  \zeta_{123}$, which is a function of two angles \cite{Addis_2025}. The second and third lines in \Eqref{eq:FFF_mean} are the shot noise contributions to the bispectrum. Contrary to the power spectrum case, these terms couple shot noise and a cosmology-dependent signal, which is why we include them in the theory model rather than subtracting them in the estimator. Taking the ensemble average of \Eqref{eq:B_est} together with \Eqref{eq:FFF_mean}, the plane-parallel and distant-observer approximations, we obtain the theory prediction for the bispectrum multipoles on the light cone, given by
\begin{equation}
    \cB_\ell(\cT) = \frac{1}{I^B_\ell} \int\! d^3\vx\,
    \Omell^B(z)\, B_\ell(\cT,z), \label{eq:bsm_weighted}
\end{equation}
where we defined the bispectrum weights 
\begin{align}
    \Omega_\ell^B(z) \equiv \nbar^3(z) \tilde{w}^2(z) w_\ell(z). \label{eq:Omega_B}
\end{align}
Moreover, the bispectrum multipoles are defined as \cite{Scoccimarro_1999, euclidcollaboration2026euclidpreparationgalaxypower}
\begin{widetext}
    \begin{align}
        B_\ell(\cT, z)
            &\equiv \frac{2\ell+1}{2}
            \int_{-1}^{1}\! d\mu_1 \int_0^{2\pi}\! \frac{d\phi_{12}}{2\pi}\,
            \cL_\ell(\mu_1) \biggl[ B(\cT,\mu_1,\phi_{12},z)
            + \sum_{i=1}^3 \frac{P_g(\vk_i,z)}{\nbar(z)}
            + \frac{1}{\nbar^2(z)}
            \biggr] \,, \label{eq:B_ell}
    \end{align}
    where
    \begin{align}
        B(\cT,\mu_1,\phi_{12},z) 
            =&\ \cZ_1(\vk_1, z) \cZ_1(\vk_2, z) \cZ_1(\vk_3, z) B_m(\cT, z) \notag \\[3pt]
            &+ 2\,\cZ_1(\vk_1, z) \cZ_1(\vk_2, z) \cZ_2(\vk_1, \vk_2, z) \Plin(k_1, z) \Plin(k_2, z)
            + 2\ \mathrm{perm.},
    \end{align}
\end{widetext}
consisting of a contribution from the primordial matter bispectrum $B_m$ given by \Eqref{eq:B_prim}, and the well-known clustering contributions in the second line. The Poissonian shot noise parts are the second and third terms in \Eqref{eq:B_ell}, and they also depend on $\fNL$ through the power spectrum $P_g(\vk_i, z)$. The bispectrum model is accurate to linear order in $\fNL$, with neglected contributions of order $\fNL^2$. We note that higher orders in $\fNL$ arise due to the products of the kernels. However, since these terms are beyond the accuracy of the model, they do not affect the perturbative validity.\\

Finally, the last step of the theory modeling is the weighted bispectrum covariance matrix on the light cone. The covariance matrix is defined as
\begin{align}
  \begin{aligned}
    \mathrm{Cov}&\left[ \hat{B}_\ell(\cT), \hat{B}_{\ell'}(\cT') \right] \\[3pt]
    &= \langle \hat{B}_\ell(\cT) \hat{B}_{\ell'}(\cT')\rangle
       - \langle \hat{B}_\ell(\cT)\rangle \langle\hat{B}_{\ell'}(\cT')\rangle
    \\[6pt]
    &\equiv \delta^K_{\cT \cT'} \cC^B_{\ell \ell'}(\cT).
  \end{aligned}
\end{align}
Since the estimator is defined for ordered triangles, the covariance is only non-zero if the two triangles $\cT$ and $\cT^\prime$ coincide. A detailed derivation is provided in \Appref{ap:cov_bsm}, which yields
\begin{widetext}
\begin{align}
	\cC^B_{\ell \ell^\prime}(\cT)
	=&\ 
	\frac{1}
	        {I^B_\ell I^B_{\ell^\prime}} 
	\int\! d^3\vx\ \Omell^B(z) \Omega^B_{\ell^\prime}(z) C^B_{\ell \ell^\prime}(\cT, z),\\[8pt]
	C^B_{\ell \ell^\prime}(\cT, z)
	=&\
    (-1)^{\ell^\prime} (2\ell + 1) (2\ell^\prime + 1) \lambda_\cT \notag \\[3pt]
	& \quad \times \int_{-1}^{1}\! \frac{d\mu_1}{2} \int_0^{2\pi}\! \frac{d\phi_{12}}{2\pi}\ 
    \Biggl\{
	\left[ 
	   s_1\, \cL_\ell(\mu_1) \cL_{\ell^\prime}(\mu_1)
	+ s_2\, \cL_\ell(\mu_1) \cL_{\ell^\prime}(\mu_2)
	+ s_3\, \cL_\ell(\mu_1) \cL_{\ell^\prime}(\mu_3) 
	\right]  \notag \\
	&\qquad \qquad  \qquad \qquad \qquad  \times
    \left[ P_g(\vk_1, z) + \frac{1}{\nbar(z)}\right] 
	  \left[ P_g(\vk_2, z) + \frac{1}{\nbar(z)}\right] 
	\left[ P_g(\vk_3, z) + \frac{1}{\nbar(z)}\right] \Biggr\}, \label{eq:bsm_cov}
\end{align}
\end{widetext}
where the prefactor $\lambda_\cT = (2\pi)^6/8\pi^2 k_1 k_2 k_3 dk^3$ contributes to the mode counting and the symmetry factors are given in \Tabref{tab:sym_factors} \cite{Rizzo_2023}.\\
\begin{table}[h!]
  \centering
  \begin{tabular}{lcccc}
    \toprule
    triangle shape & constraint & $s_1$ & $s_2$ & $s_3$\\
    \midrule
	equilateral 			& $k_1 = k_2 = k_3$ 		& $2$ & $2$ & $2$ \\
	isosceles I (squeezed) 	& $k_1 = k_2 > k_3$ 		& $1$ & $1$ & $0$ \\
	isosceles II (folded) 	& $k_1 > k_2 = k_3$ 		& $2$ & $0$ & $0$ \\
	scalene (general) 		& $k_1 > k_2 > k_3$ 		& $1$ & $0$ & $0$ \\
    \bottomrule
  \end{tabular}
  \caption{Symmetry factors $s_1$, $s_2$, and $s_3$ for different triangle shapes.}
  \label{tab:sym_factors}
\end{table}

Finally, we clarify the distinction between the fluctuation field weights $w_\ell$ and $\tilde{w}$, defined in \Eqsref{eq:F_tilde, eq:Fell}, and the summary statistic weights $\Omega_\ell$ in \Eqsref{eq:psm_weighted, eq:bsm_weighted}. These weights are related via \Eqsref{eq:Omega_P, eq:Omega_B} for the power spectrum and bispectrum, respectively. Even in the absence of fluctuation field weights, $w_\ell=\tilde{w}=1$, the summary statistics are still weighted by the number density. \\

For a more direct interpretation, we consider weights applied to the density contrast $\delta_g(x) = F(\vx)/\nbar(z)$, as they absorb the $\nbar(z)$-weighting. To see this explicitly, we define the weighted density contrast as
\begin{align}
    \delta_w(\vx) \equiv w_\delta(z) \delta_g(\vx) = \nbar(z) w(z) \delta_g(\vx),
\end{align}
where $w_\delta(z)$ are the density contrast field weights and $w(z)$ are the weights applied to the fluctuation field $F(\vx)$. Then, the summary statistic weights read
\begin{align}
    \Omega_\ell^P(z) &\equiv \tilde{w}_\delta(z) w_{\delta,\ell}(z), \\
    \Omega_\ell^B(z) &\equiv \tilde{w}_\delta^2(z) w_{\delta,\ell}(z),
\end{align}
with no additional number density contributions.\\

For instance, the commonly employed FKP weights for the density contrast read \cite{Feldman_1994}
\begin{align}
    w_\delta(z) = \left(P_0 + \frac{1}{\nbar(z)} \right)^{-1}, \label{eq:w_delta_FKP}
\end{align}
where $P_0$ is the power spectrum monopole at a representative $k$-scale. Notably, the summary statistic weights $\Omega_\mathrm{FKP}^P = w_\delta^2(z)$ and $\Omega_\mathrm{FKP}^B = w_\delta^3(z)$ are given by the power spectrum and bispectrum inverse covariance, respectively.\footnote{Note that weights are invariant under redshift-independent factors. Thus, the number of modes $N_k$ in the covariance does not contribute to the weights.} This makes explicit that FKP weighting is inverse-variance weighting, a connection that is less apparent from the fluctuation field weights.

%% file: sections/section3.tex
\section{Optimal Weights}\label{sec:3-opt-weights}

\subsection{Notation}
In the previous section, we defined how the weights are applied to the galaxy fluctuation field $F(\vx)$ and how that propagates to the observables: the power spectrum and bispectrum, and their covariance matrices. We find that both observables have the exact same functional dependence on the weights in the plane-parallel and distant-observer approximations. Therefore, we derive the optimal weights schematically for both summary statistics simultaneously. To this end, we introduce new notation that generalizes the results of the previous section. \\

First, we use the same symbol for both the power spectrum and the bispectrum weights
\begin{equation}
    \Omega_\ell(z) =
    \begin{cases}
        \nbar^2(z)\, \tilde{w}(z)\, w_\ell(z) & \text{power spectrum}, \\
        \nbar^3(z)\, \tilde{w}^2(z)\, w_\ell(z)  & \text{bispectrum},
    \end{cases}
\end{equation}
where the functions $\tilde{w}(z)$ and $w_\ell(z)$ are the weights that are directly applied to the catalog, as explained in \Eqsref{eq:F_tilde, eq:Fell}. Then, the normalization is defined as $I_\ell = \int\! d^3\vx\ \Omell(z)$.\\

Second, we define all weighted quantities using calligraphic letters, while unweighted quantities are written in standard italic type. We denote the observables by $\cO_\ell(\cT)$ and $O_\ell(\cT, z)$, where $\cT$ represents either a single wavenumber $k$ or ordered triangles $(k_1, k_2, k_3)$ for the power spectrum and bispectrum, respectively. They are defined as
\begin{align}
    \cO_\ell(\cT) &\equiv \int\! dz\, \frac{dV}{dz} \Omega_\ell(z)\, O_\ell(\cT, z), \label{eq:O_weighted} \\
    O_\ell(\cT, z) &\equiv
    \begin{cases}
        P_\ell(k, z) & \text{power spectrum}, \\
        B_\ell(\cT, z)  & \text{bispectrum},
    \end{cases}
\end{align}
where we express the integral with respect to redshift, with $dV/dz = 4\pi\, f_\mathrm{sky} \chi^2(z) d \chi/dz$, $d \chi/dz = c/H(z)$ and comoving distance $\chi(z)$. Furthermore, we intentionally omit the normalization $I_\ell$ in $\cO_\ell(\cT)$, which simplifies the derivation, as explained in the next subsection. Lastly, we define the unnormalized covariance matrices via
\begin{align}
    \cC_{\ell \ell^\prime}(\cT) 
    =
    \int\! dz\, \frac{dV}{dz} \Omega_\ell(z) \Omega_{\ell^\prime}(z)\, C_{\ell \ell^\prime}(\cT, z), \label{eq:cov_weighted}
\end{align}
where $C_{\ell \ell^\prime}(\cT, z)$ is defined in \Eqsref{eq:psm_cov, eq:bsm_cov} for the power spectrum and bispectrum, respectively.

\subsection{Maximizing the Fisher Information}
Obtaining optimal weights for local PNG is a functional optimization problem. Uncertainties of cosmological parameters can be estimated using the Fisher information matrix. In particular, the estimate for the marginalized standard deviation on $\fNL$ is given by $\sigma_{\fNL}[\Omega_\ell] = \sqrt{(\cF^{-1}[\Omega_\ell])_{ff}}$, which is a functional with respect to the weights $\Omega_\ell(z)$. Here, $\cF$ is the Fisher information matrix and $ff$ represents the index pair corresponding to $\fNL$. To remain analytically tractable, we derive the optimal weights by maximizing the PNG Fisher information $\cF_{\fNL}$ with respect to the weights $\Omega_\ell(z)$.\\

To further simplify this problem, we neglect cross-covariance between different multipoles, adopting $\cC_{\ell \ell^\prime} \approx \delta^K_{\ell \ell^\prime} \cC_{\ell \ell}$. This approximation is motivated by the fact that most information is contained in the monopole, whereas higher-order multipoles have a lower signal-to-noise ratio. Later, in \Secref{sec:consistency}, we quantify the impact of this approximation by comparing the results to numerical optimization in \Figref{fig:opt-weights-compare}. Extensions beyond the diagonal covariance matrix are discussed in \Appref{ap:bin_av_non_diag_weights}. We emphasize that the diagonal covariance is only used in the derivation of the weights, while the Fisher forecasts presented in \Secref{sec:4-fisher} include cross-correlations between multipoles.\\

Next, we derive the maximization of the PNG Fisher information $\cF_{\fNL}[\Omega_\ell]$. To compute the Fisher information, one has to use the normalized theory prediction $\cO_\ell/I_\ell$ and covariance matrix $\cC_{\ell \ell} / I^2_\ell $. However, these cancel out exactly, which is why we use the unnormalized quantities introduced in this section. Moreover, we hold the covariance fixed at the fiducial cosmology and, therefore, neglect any derivatives acting on it. Thus, the PNG Fisher information reads
\begin{align}
	\cF_{\fNL}
	&= \sum_{\ell, \cT} 
    \frac{\left( \partial_{\fNL} \cO_\ell \right)^2}{\cC_{\ell \ell}} \equiv \sum_{\ell, \cT} \cF_{\ell, \cT}, \label{eq:per-bin-Fisher}
\end{align}
where we defined the per-bin Fisher information $\cF_{\ell, \cT}$ and we dropped all function arguments to avoid clutter. To compute $\delta_{\Omega_\ell} \cF_{\fNL}$, we first compute the derivatives of the theory prediction and the covariance, given by
\begin{align}
    \delta_{\Omega_\ell} \cO_{\ell^\prime} &= \delta^K_{\ell \ell^\prime}\, dV/dz\ O_{\ell},\\
    \delta_{\Omega_\ell} \cC_{\ell^\prime \ell^\prime} &= 2\delta^K_{\ell \ell^\prime}\, dV/dz\ \Omega_{\ell}  C_{\ell \ell}.
\end{align}
Therefore, maximizing $\cF_{\fNL}$ is obtained by
\begin{align}
    0 &= \delta_{\Omega_\ell} \cF_{\fNL} \notag \\[3pt]
    &= 2 \frac{dV}{dz} \Biggl[ \sum_{\cT} \frac{\left( \partial_{\fNL} \cO_\ell \right)\left( \partial_{\fNL} O_\ell \right)}{\cC_{\ell \ell}} \notag \\[3pt]
    &\qquad - \Omell(z) \sum_{\cT} \frac{\left( \partial_{\fNL} \cO_\ell \right)^2}{\cC^2_{\ell \ell}} C_{\ell \ell} \Biggr]. \label{eq: dF_dOmega}
\end{align}
As $\cO_\ell$ and $\cC_{\ell \ell}$ depend on the weights, the implicit solution of the optimal weights for PNG is given by
\begin{align}
\boxed{
    \Omega_\ell(z)
    = \Psi[\Omell^*] \equiv
    \left< \frac{\partial_{\fNL} O_\ell}{\partial_{\fNL} \cO_\ell} \right>_{\cF_{\ell,\cT}}
    \Big/
    \left< \frac{C_{\ell\ell}}{\cC_{\ell\ell}} \right>_{\cF_{\ell,\cT}}
} \label{eq:opt_weights}
\end{align}
For clarity, we used a shorthand notation for the weighted average
\begin{align}
    \left< . \right>_{\cF_{\ell,\cT}} \equiv \frac{\sum_{\cT} \cF_{\ell,\cT}\ (.)}{\sum_{\cT} \cF_{\ell,\cT}},
\end{align}
where the weights are given by the per-bin PNG Fisher information $\cF_{\ell,\cT}$. For the remainder of this paper, we refer to these as \textit{$k$-bin-averaged optimal weights}.\\

The implicit solution for the optimal weights in \Eqref{eq:opt_weights} is an operation that maps an initial guess for the optimal weights $\Omell^*(z)$ onto new weights $\Omell(z)$. These updated weights $\Omell(z)$ yield larger Fisher information $\cF_{\fNL}$, or, if converged, the same Fisher information. This procedure is called fixed-point iteration. In \Appref{ap:iterative-opt-weights-proof}, we show that the Fisher information is bounded from above and does not decrease at any step, which proves convergence of the Fisher information. \\

Furthermore, to obtain some intuition for the $k$-bin-averaged optimal weights, we first consider a further simplification. A closely related optimization problem is maximizing the Fisher information $\cF_{\ell,\cT}$ for each multipole and triangle bin $(\ell, \cT)$ separately. These weights are trivially obtained by dropping the sum over the triangles in \Eqref{eq:opt_weights}. Since Fisher information is invariant under redshift-independent rescalings of the weights, we find
\begin{align}
\boxed{
    \Omega_{\ell, \cT}(z) = \frac{\partial_{\fNL} O_\ell}{C_{\ell\ell}},
} \label{eq:opt-per-bin-weights}
\end{align}
which we call \textit{per-$k$-bin optimal weights}. This is the explicit solution, which depends on the redshift $z$, multipoles $\ell$, and triangles $\cT$. These weights are a well-known statistical tool for optimally compressing data while preserving the redshift-dependent signal $\partial_{\fNL} O_\ell$ and the additional redshift-dependent variance $C_{\ell \ell}$. In \Appref{ap:iterative-opt-weights-proof}, we show that these weights saturate the upper bound on the per-bin Fisher information $\cF_{\ell, \cT}$, implying the per-$k$-bin optimal weights provide the most optimal redshift compression per multipole and triangle bin. \\

In a cosmological context, this type of weighting has been applied several times to the power spectrum \cite{Castorina_2019, Cagliari_2025, Mueller_2018, Tegmark_1997, Zhu_2015}. Particularly, in the context of local PNG, \cite{Castorina_2019} found similar power spectrum optimal weights, deriving them from the optimal quadratic estimator. We want to emphasize two differences. First, \cite{Castorina_2019} combines optimal weights, constructed from the signal $\partial_{\fNL} O_\ell$, with standard FKP weights $\Omega^P_\mathrm{FKP} = [P_0 + 1/\nbar(z)]^{-2} \propto C^{-1}_{FKP}$, as explained in \Eqref{eq:w_delta_FKP}. Here, $C_{FKP}$ is approximately the power spectrum covariance evaluated at a representative power spectrum amplitude $P_0$. However, in this paper, we derived the multipole-dependent covariance in redshift space in \Eqsref{eq:psm_cov, eq:bsm_cov}, leading to additional contributions. We note that the redshift dependence of FKP weights is driven by the number density. However, we do not expect significant differences, as the relevant contribution of optimal weighting is the PNG response $\partial_{\fNL} P_\ell$. Second, \cite{Castorina_2019} derives the weights $\tilde{w}$ and $w_\ell$, which enter the two separate galaxy overdensity fields defined in \Eqsref{eq:F_tilde, eq:Fell}. However, our approach derives $\Omega^P_\ell = \nbar^2\tilde{w}w_\ell$, since these appear as a product in the plane-parallel and distant-observer approximations. Therefore, our result does not specify what the exact weights $\tilde{w}$ and $w_\ell$ should be. We require only that $\tilde{w},w_\ell \in \mathbb{R}$ and $\tilde{w} \neq w_0$ if $\tilde{w}w_\ell$ changes its sign in the considered redshift range. Therefore, we leave the investigation of how different splits of these weights perform in a real analysis as an open question for the future. \\

While the per-$k$-bin optimal weights $\Omega_{\ell, \cT}(z)$ provide simplicity, they come at the cost that one has to specify a reference triangle $\cT$. We discuss this in more detail in \Secref{sec:k-dep-weights}. However, we note that we can utilize these weights as an initial guess for the $k$-bin-averaged weights in \Eqref{eq:opt_weights}.\\

After discussing how to maximize the Fisher information per multipole and triangle, we provide some statistical intuition for the $k$-bin-averaged optimal weights. The numerator is the redshift-dependent PNG response $\partial_{\fNL}O_\ell$ normalized to the weighted response $\partial_{\fNL} \cO_\ell$. For theory predictions $O_\ell$ that are separable in redshift and triangle dependence, this term is simply proportional to the redshift evolution of the PNG signal. While this holds for the power spectrum on large scales \cite{Castorina_2019}, this is not the case for the bispectrum, which has a more complicated $k$-dependence. For non-separable theory predictions, this ratio puts greater emphasis on triangles that contain a strong signal in the unweighted response $\partial_{\fNL}O_\ell$ and a weaker signal in the weighted one $\partial_{\fNL} \cO_\ell$. The same logic applies to the covariance ratio in the denominator. Finally, both the numerator and denominator are weighted by the per-bin Fisher information, $\cF_{\ell,\cT}$. As a result, the response or covariance ratios are upweighted by $\cF_{\ell,\cT}$ for triangles that strongly contribute to the total Fisher information per multipole $\cF_\ell \equiv \sum_\cT \cF_{\ell,\cT}$, and correspondingly downweighted for triangles with little Fisher information.

%% file: sections/section4.tex
\section{Results}\label{sec:4-fisher}
In this section, we perform Fisher forecasts to evaluate three different weighting schemes: FKP weights, $k$-bin-averaged optimal weights \Eqref{eq:opt_weights}, and per-$k$-bin optimal weighting \Eqref{eq:opt-per-bin-weights}. The Fisher matrix is defined as
\begin{align}
    \cF_{ij} 
    &= \sum_{\ell, \ell^\prime, \cT} \left( \partial_{\theta_i} \cO_{\ell} \right) \left( \cC^{-1}\right)_{\ell \ell^\prime} \left( \partial_{\theta_j} \cO_{\ell^\prime} \right), \label{eq:Fisher_matrix}
\end{align}
where $\mathbf{\theta}_P = \{ \Delta b_1, \fNL\}$ and $\mathbf{\theta}_B = \{ \Delta b_1, \Delta b_2, \Delta b_{\cG_2}, \fNL\}$ are the varied parameters for the power spectrum and bispectrum, respectively. The fiducial values are given by $\Delta b_1=\Delta b_2=\Delta b_{\cG_2}=0$ and $\fNL=0$. Here, $\Delta b_1$, $\Delta b_2$, and $\Delta b_{\cG_2}$ are redshift-independent bias offsets of the linear bias and the second-order biases, respectively. The weighted theory prediction $\cO_\ell$ and covariance $\cC_{\ell \ell^\prime}$ are given in \Eqsref{eq:O_weighted, eq:cov_weighted}. Moreover, we adopt fiducial cosmological parameters from Planck 2018. We report the marginalized $\fNL$ constraints $\sigma_{\fNL} = \sqrt{(\cF^{-1})_{ff}}$.\\

We adopt a DESI-like survey configuration, motivated by the recent PNG constraints obtained from DESI data \cite{chaussidon2025constrainingprimordialnongaussianitydesi, Adame_2025}. After specifying the setup, we move on to study the triangle dependence of the per-$k$-bin optimal weights. Once we understand the impact of the reference scale, we present the uncertainties $\sigma_{\fNL}$ for the three weighting schemes in \Tabref{tab:desi_baseline_results}. Finally, to build intuition on how the improvement over FKP weights depends on survey properties, we systematically vary the bias parameters $\bphi$ and $b_1$ and the number density $\nbar(z)$.

\subsection{Setup}
\begin{figure}[t]
    \centering
    \includegraphics[width=\columnwidth]{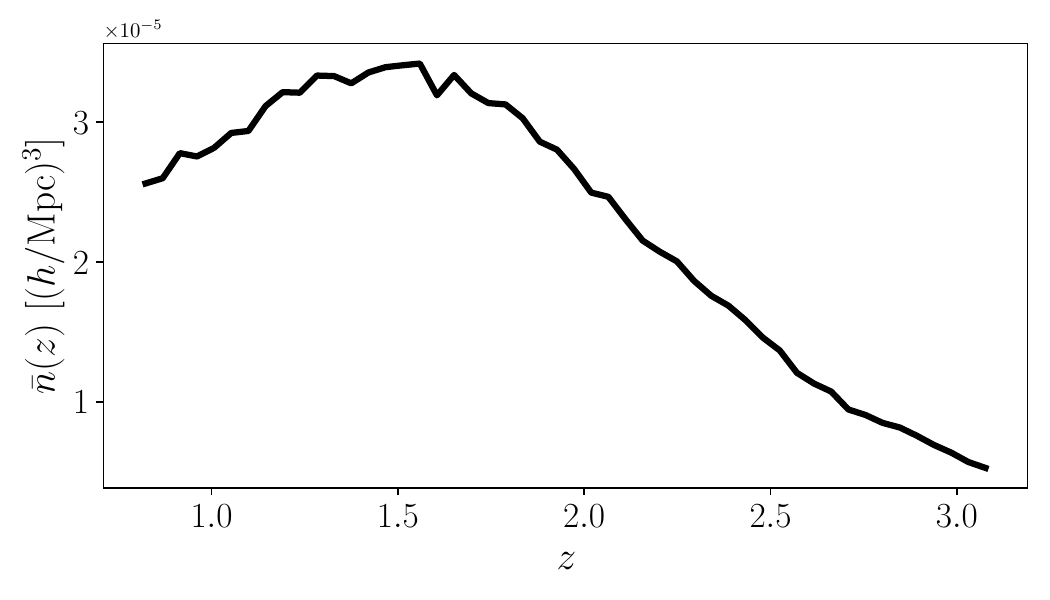}
    \caption{Mean number density of the DESI DR1 QSO-all NGC catalog as a function of redshift $z \in [0.8, 3.1]$ \cite{desicollaboration2026datarelease1dark}.}
    \label{fig:nbar}
\end{figure}

First, we outline all ingredients relevant to the Fisher forecast. For simplicity, we use the publicly available DESI DR1 QSO catalog for the North Galactic Cap (NGC) only, in combination with the sky fraction $f_\mathrm{sky}=0.339$ of the total DESI footprint of approximately $14000\ \mathrm{deg}^2$ \cite{desicollaboration2016desiexperimentisciencetargeting, schlafly2024surveyoperationsdarkenergy}. This choice is justified as the corresponding South Galactic Cap (SGC) catalog yields a similar number density, leading to negligible effects on the weights. Moreover, we are mostly interested in the gain over FKP weights, which is independent of the survey area. Following recent analyses, we use the QSO-all dataset with a redshift range of $0.8<z<3.1$. To compute the weighted response and covariance, we divide this redshift bin into $50$ sub-bins and perform the radial integration using a Riemann sum. Moreover, constructing optimal weights requires the redshift evolution of the number density $\nbar(z)$, extracted from the catalog presented in \Figref{fig:nbar}, and the relevant bias parameters. \\

The linear bias of the DESI QSO sample is fit to be \cite{chaussidon2025constrainingprimordialnongaussianitydesi}
\begin{align}
    b_1(z) = \left\{\alpha_{b} \left[ (1+z)^2 - 6.565\right] + \beta_{b}\right\} + \Delta b_1, \label{eq:b1_fit}
\end{align}
where $\Delta b_1$ is a redshift-independent bias offset varied in the Fisher forecast. Further, we adopt $\alpha_b = 0.237$, and $\beta_b = 2.328$. For the QSO-all sample, the linear bias lies within $ 1.54 < b_1 < 4.76$.\\

To estimate the second-order biases $b_2(z)$ and $b_{\cG_2}(z)$, we use parameterizations in terms of the linear bias $b_1$. For $b_2(b_1)$, we adopt the results obtained by \cite{Lazeyras_2016}. They used separate universe simulations for different long-wavelength perturbations and measured the halo contrast response $\delta_h$ to estimate the biases. This procedure was repeated at several redshifts to obtain a robust third-order polynomial fit in $b_1$. The range of validity of this fit is estimated to be $1 \lesssim b_1 \lesssim 10$, which covers the range of the DESI QSO linear bias $b_1(z)$. Using the bias expansion in $\{\delta, \delta^2/2, \cS^2\}$, given in \Eqref{eq:delta_g_with_S2}, they find $\tilde{b}_2(b_1) = 0.412 - 2.143\, b_1 + 0.929\, b_1^2 + 0.008\, b_1^3$.\\

In contrast, \cite{Baldauf_2012} analytically derived the tidal bias $\tilde{b}_{s^2}$ by assuming it arises solely through gravitational evolution, starting from a vanishing primordial tidal bias:
\begin{align}
    {b}_{\cG_2}(b_1) = \tilde{b}_{s^2}(b_1) + \Delta b_{\cG_2}= \left[ -\frac{2}{7}\left( b_1 - 1\right) \right] + \Delta b_{\cG_2}
\end{align}

In this paper, we employ a bias expansion in terms of the operators $\{\delta, \delta^2/2, \cG_2\}$, in \Eqref{eq:delta_g}. Using \Eqref{eq:bias_relations}, we relate the fitted second-order bias $\tilde{b}_2$ to our bias convention $b_2 = \tilde{b}_2 + 4/3\ \tilde{b}_{s^2}$, obtaining
\begin{align}
    b_2 &= \Big[ 0.412 - 2.143\, b_1 + 0.929\, b_1^2 + 0.008\, b_1^3 \notag \\
    &\quad - \frac{8}{21}(b_1 - 1)\Big] + \Delta b_2.
\end{align}
For the second order biases we introduced the bias offsets $\Delta b_2$ and $\Delta b_{\cG_2}$ that are varied in the Fisher forecast.\\
\begin{figure}[t]
    \centering
    \includegraphics[width=\columnwidth]{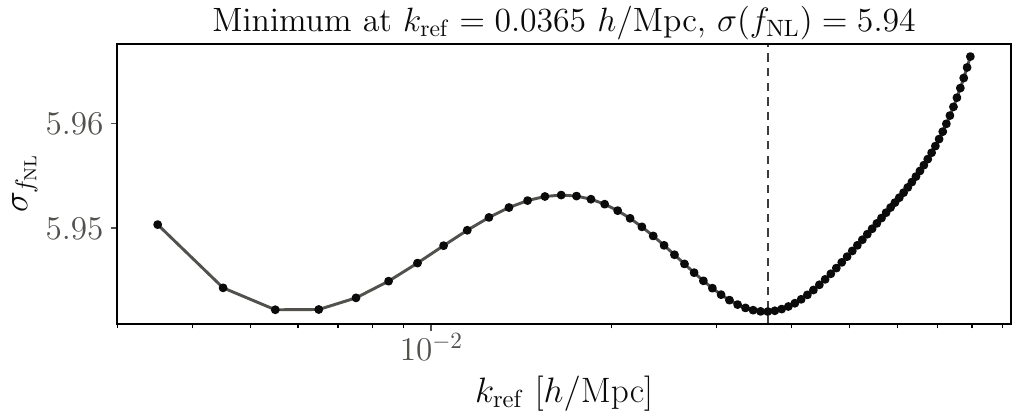}
    \caption{This figure shows the marginalized PNG uncertainty $\sigma_{\fNL}$ obtained from a power spectrum Fisher forecast of the linear bias offset $\Delta b_1$ and the PNG parameter $\fNL$. The uncertainty is shown as a function of the reference wavenumber $\kref \in [0.003, 0.08]\, \hMpc$ at which the per-$k$-bin optimal weights in \Eqref{eq:opt-per-bin-weights} are evaluated. The corresponding weights are presented in \Figref{fig:weights-kref-psm}. Their dependence on the reference scale $\kref$ has a negligible effect on $\sigma_{\fNL}$.}
    \label{fig:fisher-scan-kref-psm}
\end{figure}

These are the standard deterministic bias parameters arising at second order in perturbation theory. In the presence of PNG, two further bias parameters, $\bphi$ and $\bphidelta$, appear at linear order in $\fNL$. The DESI analysis adopts the modified universality relation
\begin{align}
    \bphi(z) = 2 \delta_c [b_1(z) - p], \label{eq:bphi}
\end{align}
where $\delta_c = 1.686$ is the critical overdensity for spherical collapse. For the QSO sample, $p=1.6$ was used to account for a recent merger history of the observed quasars \cite{chaussidon2025constrainingprimordialnongaussianitydesi, Slosar_2008}. The second order PNG bias $\bphidelta$ is parameterized by \cite{Baldauf_2011, Cagliari_2025}
\begin{align}
    \bphidelta(z)
    =&\ \bphi(z) + 2 \left[ \delta_c b_2(z) - b_1(z) + 1 \right], \label{eq:bphidelta}
\end{align}
which assumes coevolution of $\tilde{b}_{s^2}(z)$ that enters through $b_2(z)$. Moreover, $\bphidelta(z)$ only depends on the modified universality relation value $p$ through $\bphi$. We note that \Eqref{eq:bphidelta} is expressed in the bias basis used in this paper, given in \Eqref{eq:delta_g}.\\

The final ingredient to match the DESI setup is the $k$-binning. For the power spectrum, we follow \cite{chaussidon2025constrainingprimordialnongaussianitydesi}, and use $\kmin=0.003\, \hMpc$, $\kmax=0.08\,\hMpc$, and $dk=0.001\, \hMpc$ for both the monopole and the quadrupole.\footnote{Note that \cite{chaussidon2025constrainingprimordialnongaussianitydesi} use $dk=0.001\, \hMpc$ for the monopole and $dk=0.002\, \hMpc$ for the quadrupole. However, since most of the constraining power is coming from the monopole, we adopt the monopole bin width for both multipoles.} For the bispectrum monopole and quadrupole, we adopt $\kmin=0.002\, \hMpc$ following \cite{chudaykin2025reanalyzingdesidr13}, and linearly spaced bins of width $dk=0.005\, \hMpc$ as in \cite{Cagliari_2025}. Moreover, we use a conservative scale cut of $k_\mathrm{max}=0.077\, \hMpc$, which is close to the setup in \cite{Cagliari_2025}. We also checked that the choice of $k_\mathrm{max}$ affects the gain of optimal weighting over FKP weighting only weakly.

\subsection{\texorpdfstring{$k$}{k}-Dependent Weights}\label{sec:k-dep-weights}
Next, we begin by assessing the sensitivity of the per-$k$-bin optimal weights $\Omega_{\ell, \cT}(z)$ in \Eqref{eq:opt-per-bin-weights} to the reference scale $\cT_\mathrm{ref}$.\footnote{We note that $\cT_\mathrm{ref}$ corresponds to a single wavenumber or a triangle $(k_1, k_2, k_3)$ in the power spectrum or in the bispectrum cases, respectively. For conciseness, we refer to both cases as triangles.} The $k$-grid consists of $N$ triangles. We take each configuration as a reference triangle, construct the corresponding weights, and perform a Fisher analysis. This results in $N$ forecasts in total.\\
\begin{figure}[t]
    \centering
    \includegraphics[width=\columnwidth]{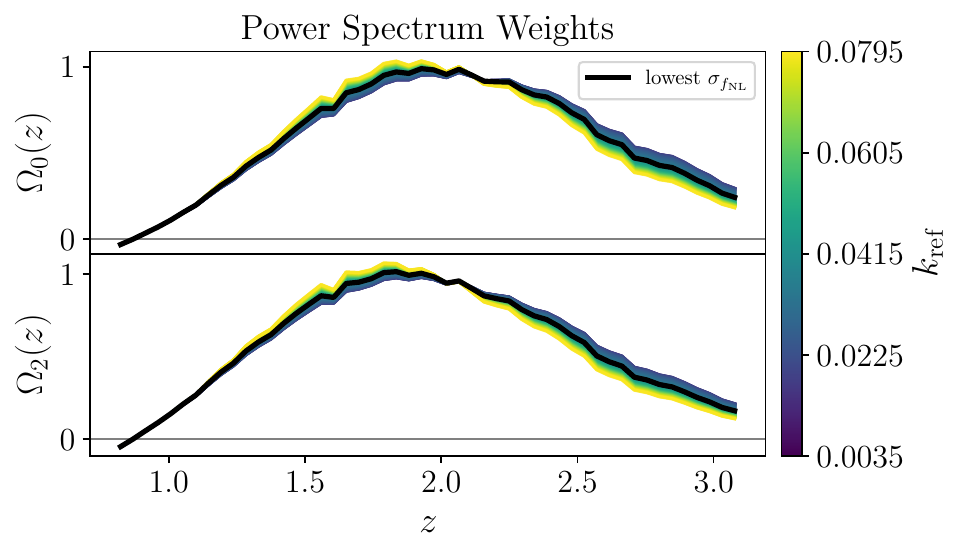}
    \caption{This figure displays the per-$k$-bin optimal weights for the power spectrum, given in \Eqref{eq:opt-per-bin-weights}, as a function of redshift $z$ and reference wavenumber $\kref$. We find very little variation in the weights evaluated at different $\kref$.}
    \label{fig:weights-kref-psm}
\end{figure}
\begin{figure*}[t]
    \centering
    \includegraphics[width=\textwidth]{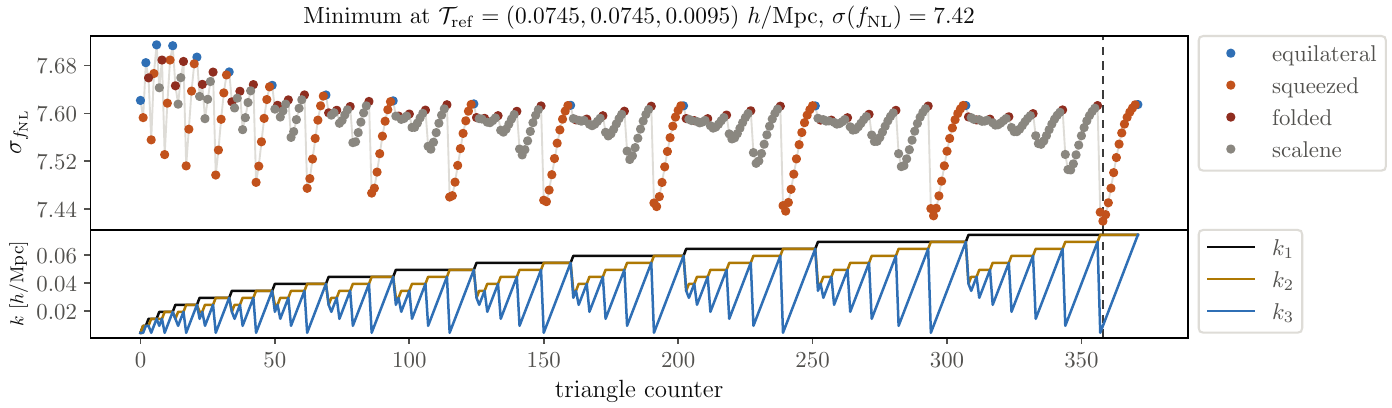}
    \caption{This figure presents the marginalized PNG uncertainty $\sigma_{\fNL}$ obtained from several bispectrum Fisher forecasts for the bias offsets $\Delta b_1$, $\Delta b_2$, $\Delta b_{\cG_2}$, and the PNG parameter $\fNL$. These forecasts utilize the per-$k$-bin optimal weights in \Eqref{eq:opt-per-bin-weights} which depend on a reference triangle $\cT_\mathrm{ref}$. The uncertainty is plotted against $372$ reference triangles that range from $\kmin = 0.002\, \hMpc$ to $\kmax = 0.077\, \hMpc$. Each of the four triangle types is depicted in separate colors, defined in \Tabref{tab:sym_factors}. While the dependence on $\cT_\mathrm{ref}$ is mild, the best reference triangle is highly squeezed.}
    \label{fig:fisher-scan-kref-bsm}
\end{figure*}

We present the power spectrum results in \Figref{fig:fisher-scan-kref-psm}, which shows the marginalized standard deviation $\sigma_{\fNL}$ as a function of the reference scale $k_\mathrm{ref}=\cT_\mathrm{ref}$ used to compute the weights. The two minima arise because the power spectrum is not injective. Nevertheless, $\sigma_{\fNL}$ depends only weakly on the choice of the reference scale, varying by less than $1\%$ across this $k$-grid. This behavior is explained by the corresponding weights in \Figref{fig:weights-kref-psm}. Since the weights are invariant under rescaling, we choose to normalize them to $\int\! dz\ |\Omega_\ell(z)|^2 = 1$. We find that the weights vary little with $k_\mathrm{ref}$, which we can understand as follows. As the power spectrum PNG response $\partial_{\fNL}P_\ell$ is separable in Fourier modes $k$ and redshift $z$, its $k$-dependence does not contribute to the weights. The response is proportional to $\bphi$, which has a root at low redshifts due to the modified universality relation that we adopt in \Eqref{eq:bphi}. Therefore, all weights are anchored to this root at low redshifts.\\

While the response provides one contribution to the weights, the remaining dependence comes from inverse-variance weighting, where $\kref$ enters. The power spectrum covariance is given in \Eqref{eq:psm_cov} and consists of the signal itself, $P_g(k ,z)$, and the shot noise, $1/\nbar(z)$. With a mean number density $\nbar(z)$ of order $10^{-5}\, (\hMpc)^3$, we are in the slightly shot-noise-dominated regime, making the impact of the power spectrum $k$-dependence negligible for weighting. We note that this reasoning might change for samples with different number densities or large linear bias.\\

\begin{figure}[b]
    \centering
    \includegraphics[width=\columnwidth]{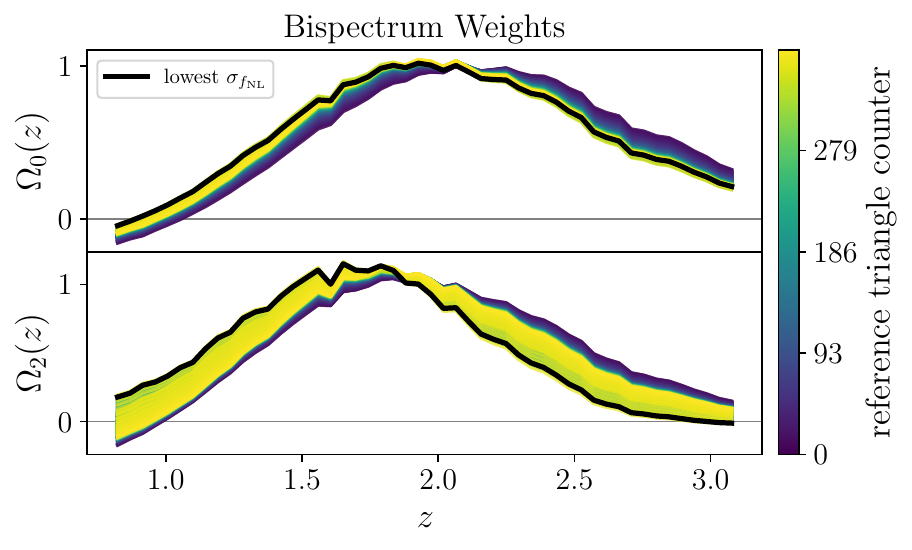}
    \caption{This plot contains the per-$k$-bin optimal weights for the bispectrum given in \Eqref{eq:opt-per-bin-weights} versus the redshift $z$. The weights are computed for $372$ distinct reference triangles, which are indicated by color.}
    \label{fig:weights-kref-bsm}
\end{figure}
Next, we turn to the bispectrum weighting. As the bispectrum is not separable in Fourier modes $k$ and redshift $z$, the response $\partial_{\fNL} B_\ell(\cT, z)$ depends on the reference triangle. Therefore, choosing a triangle $\cT_\mathrm{ref}$ is essentially equivalent to selecting a specific branch of redshift evolution. 
In \Figref{fig:fisher-scan-kref-bsm}, we find that the marginalized uncertainty $\sigma_{\fNL}$ depends only weakly on the reference scale. We use four different colors to highlight different triangle shapes. The bottom plot depicts the reference triangles versus the triangle counter. Similar to the power spectrum case, we find little spread of less than $4 \%$, which is mostly concentrated on small triangles. A general observation is that highly squeezed reference triangles perform best. For these, the bispectrum signal-to-noise ratio peaks, which gives them slightly higher priority in the weighting.\\

Additionally, the bispectrum optimal per-$k$-bin weights themselves depend only weakly on the reference triangle $\cT_\mathrm{ref}$, as shown in \Figref{fig:weights-kref-bsm}. Unlike the power spectrum weights, the reference triangle affects the roots of the weights due to non-separability. Overall, at any reference scale $\cT_\mathrm{ref}$, the PNG response pushes the weights to slightly higher redshifts.\\

Furthermore, since the QSO number density is fairly low, the bispectrum covariance in \Eqref{eq:bsm_cov} strongly shapes the weights. For samples with different number densities or bias evolutions, we expect that squeezed triangles still present a preferred reference scale. We note that the relevance of the reference scale might increase for different surveys.

\subsection{Baseline Results}\label{sec:baseline_results}
In this section, we perform a series of Fisher analyses to quantify the gain of optimal weights over standard FKP weights for a DESI-like survey. In our notation, the FKP weights \citep{Feldman_1994} are given by
\begin{align}
    \Omega_\mathrm{FKP}(z) = \left[ \frac{1}{P_0 + \frac{1}{\nbar(z)}} \right]^n. \label{eq:Omega_FKP}
\end{align}
\begin{figure*}[t]
    \centering
    \includegraphics[width=\textwidth]{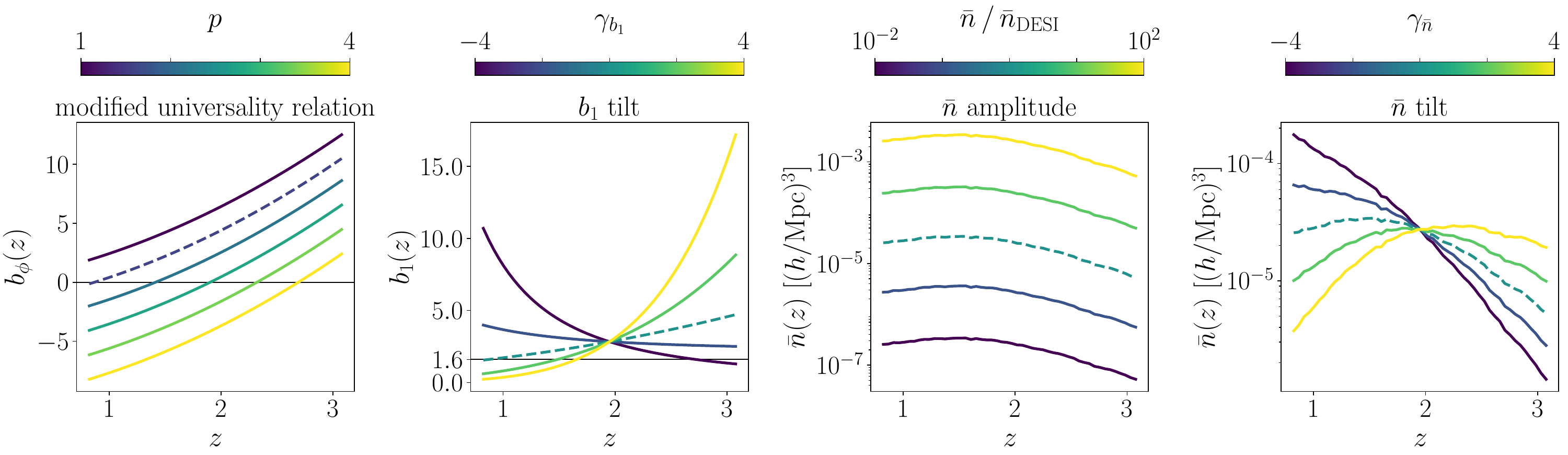}
    \caption{Redshift evolution of the bias and number-density models used in the Fisher forecasts. The first two columns show modifications to the bias model, while the last two show modifications to the number density, $\nbar(z)$. In all panels, the DESI baseline is a dashed line, and the modified models are solid lines. From left to right, we vary the linear PNG bias $\bphi$ through different values of the universality-relation parameter $p$, the redshift dependence of the linear bias $b_1(z)$ through a tilt parameterized by $\gbone$ (\Eqref{eq:b1_tilt}), the amplitude of $\nbar(z)$, and the redshift dependence of $\nbar(z)$ through a tilt $\gnbar$ (\Eqref{eq:nbar_tilt}). The second panel, which shows the $b_1$ tilt, also includes a horizontal line at $b_1=p=1.6$, indicating when the PNG bias $\bphi$ is negative.}
    \label{fig:study-inputs}
\end{figure*}
In contrast to the inverse-variance contribution of the optimal weights derived in this paper, \Eqref{eq:opt-per-bin-weights}, the FKP weights fix $P_0$ to a single value rather than retaining its redshift dependence. Matching the DESI setup \cite{chaussidon2025constrainingprimordialnongaussianitydesi}, we use $P_0 = 3 \cdot 10^4\, (\Mpch)^3$. Moreover, in \Eqref{eq:Omega_FKP}, we define $n=2$ for the power spectrum and $n=3$ for the bispectrum, corresponding to the number of fields in the respective estimator. \\

\begin{table}[b]
    \centering
    \begin{tabular}{lcc}
        \toprule
        & Power Spectrum & Bispectrum \\
        \midrule
        $\sigma_{f_{\rm NL}}^{\rm FKP}$
            & $\round{\PSMsigmafnlFKP}{\nroundsigma}$
            & $\round{\BSMsigmafnlFKP}{\nroundsigma}$ \\[5pt]
        $\sigma_{f_{\rm NL}}^{\rm opt}$ (per-$k$-bin)
            & $\round{\PSMsigmafnlPerBinOpt}{\nroundsigma}$
            & $\round{\BSMsigmafnlPerBinOpt}{\nroundsigma}$ \\[5pt]
        $\sigma_{f_{\rm NL}}^{\rm opt}$ ($k$-bin-averaged)
            & $\round{\PSMsigmafnlBinAvOptDiag}{\nroundsigma}$
            & $\round{\BSMsigmafnlBinAvOptDiag}{\nroundsigma}$ \\
        \bottomrule
    \end{tabular}
    \caption{Marginalized uncertainties on $\fNL$, obtained by Fisher forecasts for $\{\Delta b_1, \fNL \}$ in the power spectrum case and $\{\Delta b_1, \Delta b_2, \Delta b_{\cG_2}, \fNL \}$ in the bispectrum case with standard FKP weights, $k$-bin-averaged, and per-$k$-bin optimal weights, for the power spectrum and bispectrum. We find approximately $\orderedrange{\PSMperBingainOverFKP}{\PSMbinAvgainOverFKP} \%$ and $\orderedrange{\BSMbinAvgainOverFKP}{\BSMperBingainOverFKP}\%$ improvement over FKP weights, for the power spectrum and bispectrum, respectively.}
    \label{tab:desi_baseline_results}
\end{table}

The DESI-baseline results for both the power spectrum and bispectrum are given in \Tabref{tab:desi_baseline_results}. We find a significant improvement of approximately $\orderedrange{\PSMperBingainOverFKP}{\PSMbinAvgainOverFKP} \%$ for the power spectrum and $\orderedrange{\BSMbinAvgainOverFKP}{\BSMperBingainOverFKP}\%$ for the bispectrum case when using either $k$-bin-averaged or per-$k$-bin optimal weights. This demonstrates the benefit of optimal weighting for future galaxy surveys targeting PNG with the power spectrum and bispectrum.\\

We note that per-$k$-bin optimal weights may perform slightly better than $k$-bin-averaged optimal weights, as both weighting schemes optimize for the Fisher information $\cF_{\fNL}$ rather than the marginalized uncertainty $\sigma_{\fNL}$. Moreover, we select the per-$k$-bin optimal weights that minimize the marginalized uncertainty. However, only a fraction of the per-$k$-bin weighted results in \Figref{fig:fisher-scan-kref-bsm} yields a smaller marginalized uncertainty on $\fNL$. \\

Furthermore, this narrows the gap between the power spectrum and bispectrum constraining power. Without optimal bispectrum weights, the forecasted bispectrum uncertainty is approximately $\gapPSMoptBSMfkp \%$ larger compared to the optimally weighted power spectrum constraints. Optimal bispectrum weights substantially narrow this gap to $\gapPSMoptBSMopt \%$, making the bispectrum a more competitive standalone probe of local PNG.\\

Finally, we present the results for a joint power spectrum and bispectrum forecast for different sets of weights. Within the Gaussian covariance approximation, we neglect the cross-covariance between power spectrum and bispectrum. Therefore, the joint Fisher information is given by $\cF_{P+B} = \cF_{P} + \cF_{B}$, where $\cF_{P}$ and $\cF_{B}$ are the Fisher information matrices for the power spectrum and bispectrum, respectively. Then, the marginalized uncertainty reads $\sigma_{\fNL}^{P+B} = [(\cF_{P+B}^{-1})_{ff}]^{1/2}$, where $ff$ denotes the diagonal element corresponding to $\fNL$. We show the results for the joint Fisher forecasts in \Tabref{tab:desi_baseline_results_P_plus_B}. Relative to using FKP weights for both statistics, applying $k$-bin-averaged optimal weights reduces the uncertainty in $\fNL$ by $\GainPBfkpfkpTOoptopt \%$. A setup representative of the current state of the art combines an optimally weighted power spectrum \cite{Castorina_2019, chaussidon2025constrainingprimordialnongaussianitydesi, cagliari2023optimalconstraintsprimordialnongaussianity} with an FKP-weighted bispectrum \cite{ Cagliari_2025, duan2026predictingprimordialnongaussianitymeasurements}. Relative to this setup, using $k$-bin-averaged weights for both summary statistics reduces the forecasted uncertainty on $\fNL$ by $\GainPBoptfkpTOoptopt \%$. 
\begin{table}[b]
    \centering
    \begin{tabular}{lr}
        \toprule
        Applied Weights & $\sigma_{\fNL}^{P+B}$ \\
        \midrule
        $P(\mathrm{FKP}) + B(\mathrm{FKP})$ & $\round{\sigmafnlPSMfkpBSMfkp}{\nroundsigma}$ \\[5pt]
        $P(\mathrm{opt}) + B(\mathrm{FKP})$ & $\round{\sigmafnlPSMoptBSMfkp}{\nroundsigma}$ \\[5pt]
        $P(\mathrm{opt}) + B(\mathrm{opt})$ & $\round{\sigmafnlPSMoptBSMopt}{\nroundsigma}$ \\
        \bottomrule
    \end{tabular}
    \caption{Marginalized uncertainties on $\fNL$ from joint power spectrum and bispectrum Fisher forecasts for the parameter set $\{\Delta b_1,\Delta b_2,\Delta b_{\cG_2}, \fNL \}$ and three combinations of weighting schemes. Here, \textit{opt} refers to $k$-bin-averaged optimal weights, given in \Eqref{eq:opt_weights}. We find approximately a gain of $\GainPBfkpfkpTOoptopt \%$ between optimal weights and the purely FKP weights case. Moreover, when only changing the bispectrum weighting from FKP to optimal $k$-bin-averaged weights, we find a reduction of $\GainPBoptfkpTOoptopt \%$ in the forecasted $\fNL$ uncertainty.}
    \label{tab:desi_baseline_results_P_plus_B}
\end{table}

\subsection{Sample Dependence}\label{sec:sample_dependence}
Now that we have established the baseline results, we examine how this improvement changes as we vary the properties of the galaxy sample. In particular, the improvement over FKP weighting depends on the redshift evolution of the bias parameters and number density. To provide intuition for how the sample affects the weights, we qualitatively analyze four types of deviations from the baseline setup, summarized in \Figref{fig:study-inputs}. Two panels show the redshift evolution of the PNG bias $\bphi$ and linear bias $b_1(z)$, while the other two show the number density $\nbar(z)$. The dashed lines refer to the DESI baseline biases and number density, given in \Eqsref{eq:b1_fit, eq:bphi} and \Figref{fig:nbar}, respectively. The remainder of this section focuses on the bispectrum, which is the main novelty of this work. We note, however, that the findings also apply qualitatively to the power spectrum. \\

\begin{figure*}[t]
    \centering
    \includegraphics[width=\textwidth]{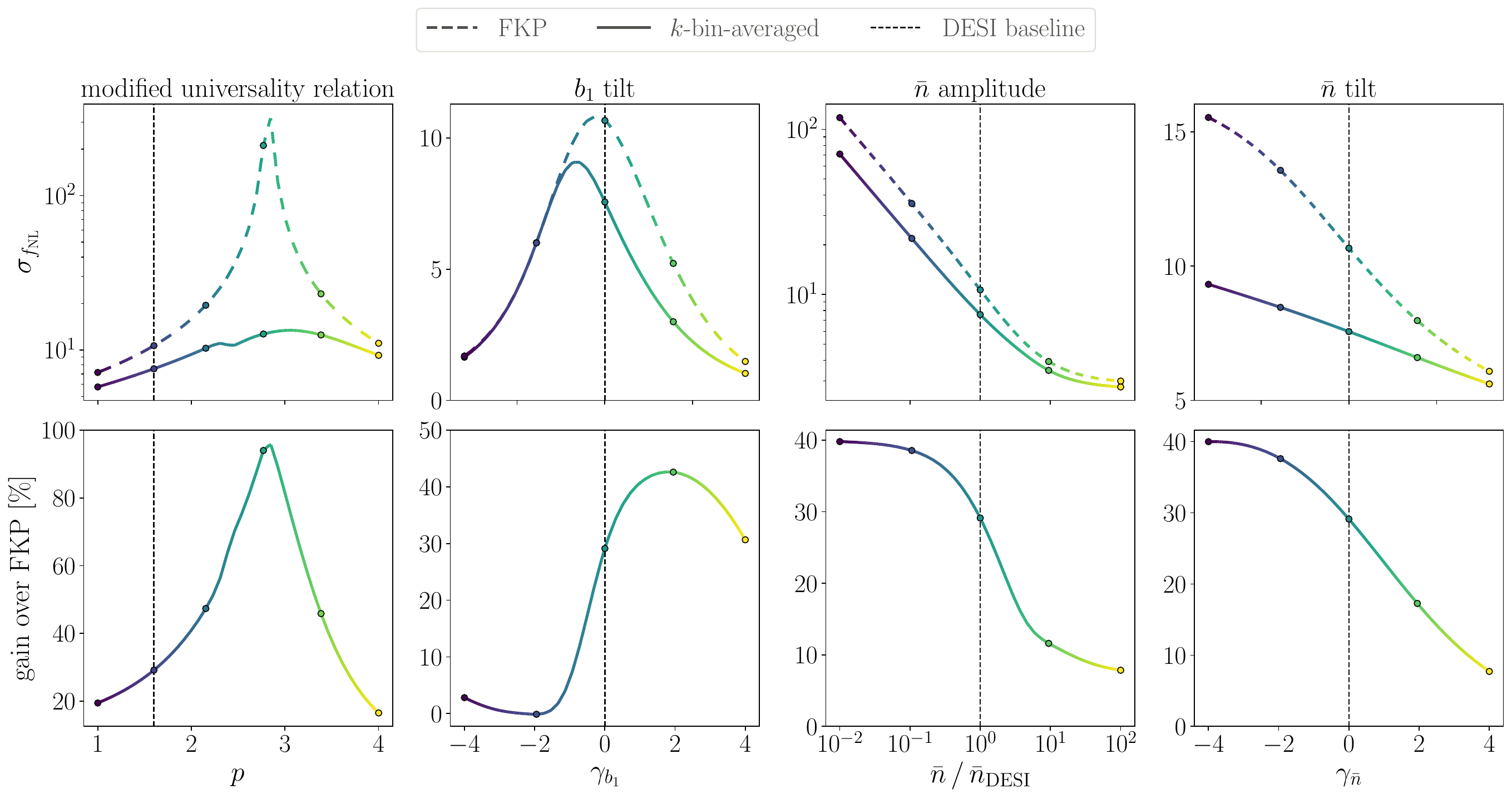}
    \caption{This figure presents the results of multiple Fisher forecasts for the parameters $\{\Delta b_1, \Delta b_2, \Delta b_{\cG_2}, \fNL\}$ using standard FKP weights and $k$-bin-averaged optimal weights of \Eqref{eq:opt_weights}. Each panel corresponds to one of four variations from the baseline of the biases or number density given in \Figref{fig:study-inputs}, with the same color scale. The upper row shows the marginalized uncertainties $\sigma_{\fNL}$ for both weighting schemes, and the lower row shows the corresponding gain $100\cdot (1 - \sigma^\mathrm{opt}_{\fNL}/\sigma^\mathrm{FKP}_{\fNL})$ in percent. The circular markers correspond to the illustrative cases presented in \Figref{fig:study-inputs}. In total, each panel contains $\NFisher$ Fisher forecasts per weighting scheme. 
    Panels within each column share an $x$-axis, corresponding from left to right to the modified universality relation value $p$, the $b_1$-tilt $\gamma_{b1}$, the number density amplitude $\nbar/\nbar_\mathrm{DESI}$, and the number density tilt $\gamma_{\nbar}$.}
    \label{fig:bsm-gain}
\end{figure*}

In the following, we consider each modification individually, first explaining how it differs from the baseline, followed by a discussion of the results. \Figref{fig:bsm-gain} presents the forecasted marginalized uncertainties $\sigma_{\fNL}$ for FKP and $k$-bin-averaged optimal weights in the first row, and the corresponding gain over FKP weights in the second row.\\

\paragraph{Modified Universality Relation:}
First, we investigate the impact of varying the modified universality relation value $p \in [1, 4]$ in \Eqref{eq:bphi}. Changing $p$ introduces a constant offset in the PNG bias $\bphi$ relative to the baseline, as illustrated in \Figref{fig:study-inputs}. For most considered $p$ values, $\bphi$ changes sign within the redshift bin, which strongly affects the inferred uncertainty of $\fNL$. Since we integrate over the entire redshift bin when computing the weighted theory prediction $\cO_\ell(\cT)$, \Eqref{eq:O_weighted}, suboptimal weights that do not account for this $\bphi$ evolution lead to partial cancellation of the PNG signal. Specifically, as FKP weights are strictly positive, they cannot retain the available PNG information.\\

The marginalized constraints $\sigma_{\fNL}$ and the gain of optimal weights over FKP weights are shown in the first column of \Figref{fig:bsm-gain}. For the frequently used universality relation $p=1$, the PNG bias $\bphi$ is positive throughout the redshift bin. In this case, optimal weighting improves the constraint by approximately $\BSMbinAvgainOverFKPUNIVERSALITYONE\%$ relative to FKP weighting by placing greater emphasis on higher redshifts, where the PNG response $\partial_{\fNL} O_\ell$ is stronger. Consequently, the optimal weights peak at slightly higher redshifts than the FKP weights. At the baseline, $p=1.6$, $\bphi$ has a root at low redshifts, which causes the optimal weights to peak at even higher redshifts. This increases the mismatch to FKP weights, leading to even larger gains of approximately $\BSMbinAvgainOverFKP \%$ for $k$-bin-averaged optimal weights. As $p$ increases further, the root of $\bphi$ shifts to higher redshifts. Accordingly, the PNG signal gradually shifts from higher to lower redshifts. In this transition, at intermediate $p$ values, the weights contain negative contributions at low redshifts and positive contributions at high redshifts. At $p\sim 2.8$, the PNG contributions maximally cancel when computing the weighted theory prediction $\cO_\ell(\cT)$ under FKP weights, leading to a sharp peak in the uncertainty $\sigma_{\fNL}$. In contrast, as optimal weights account for the redshift evolution of the PNG signal, a much smaller uncertainty on $\fNL$ is maintained, leading to significant improvements over FKP of up to $\BSMbinAvgainOverFKPUNIVERSALITYMAXIMUM\%$.\\

Finally, for even larger values of $p$, the optimal weights emphasize lower redshifts, similar to FKP weights. Thus, as $p \rightarrow 4$, the gain over FKP weights decreases rapidly.\\

\paragraph{Linear Bias Tilt:}
Next, we study how the redshift evolution of the linear bias $b_1$ affects optimal weights. To this end, we consider
\begin{align}
    b_1(z) = b_1^\mathrm{DESI}(z) \left(\frac{1 + z}{1 + \bar{z}} \right)^{\gbone}, \label{eq:b1_tilt}
\end{align}
where $\gbone \in [-4, 4]$ controls the tilt and $\bar{z}$ is the redshift bin center that sets the pivot point. Relative to the DESI baseline, for $\gbone > 0$, the bias is suppressed at $z< \bar{z}$ and enhanced at $z > \bar{z}$, while the opposite is true for $\gbone < 0$.\\

We find negligible gain over FKP weights for strongly decaying linear biases and significant improvement for rapidly growing bias evolutions. This can be understood by comparing the redshift dependence of FKP weights to that of the PNG signal. The DESI baseline sample is moderately shot-noise-dominated, $ \nbar P_0 \lesssim 1$, such that FKP weights are largely driven by the number density, $\Omega_\mathrm{FKP} \sim [\nbar(z)]^n$, with $n=2$ for the power spectrum and $n=3$ for the bispectrum. As seen in \Figref{fig:nbar}, these FKP weights emphasize the lower half of the redshift bin. For $\gbone < 0$, the FKP weights are thus already well aligned with the redshift range carrying most of the PNG information, leaving relatively little room for improvement from optimal weighting. In addition, $\sigma_{\fNL}$ decreases for both weighting schemes in this regime of $\gbone$, as the signal is concentrated where the sample has its largest number density. \\

As $\gbone$ increases, this alignment of $\sigma_{\fNL}$ breaks down. For $\gbone > 0$, the PNG signal lies predominantly at higher redshifts, which receive little weight in the FKP scheme. This leads to large gains when applying optimal weights. At the same time, a stronger PNG signal improves the constraints in either weighting scheme until the cosmic variance limit is approached. The optimal weights reach this saturation regime earlier because they retain the available information more efficiently. Consequently, the relative gain over FKP weighting decreases again for $\gbone \gtrsim 2$. \\
\begin{figure*}[t]
    \centering
    \includegraphics[width=\textwidth]{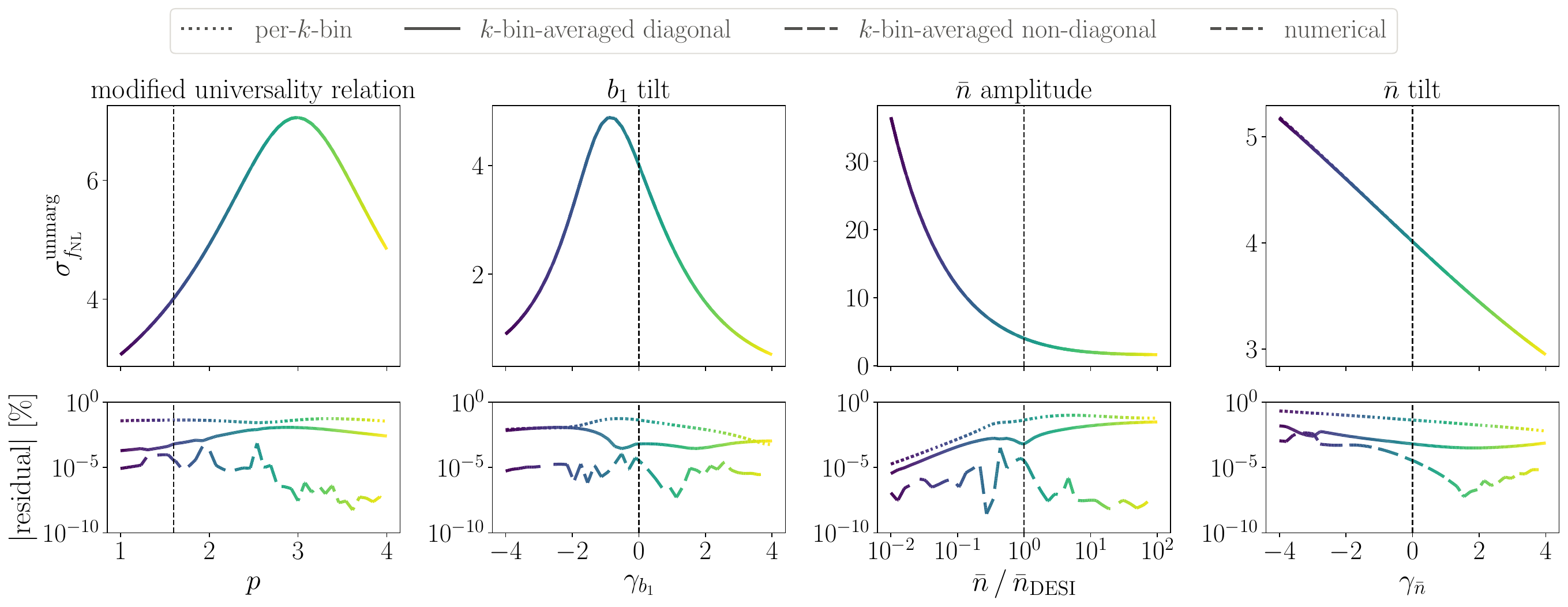}
    \caption{This figure shows the unmarginalized uncertainty $\sigma_{\fNL}$ for per-$k$-bin optimal weights in \Eqref{eq:opt-per-bin-weights} (dotted), diagonal covariance $k$-bin-averaged optimal weights in \Eqref{eq:opt_weights} (solid), non-diagonal covariance $k$-bin-averaged optimal weights in \Eqref{eq_ap:opt_weight_non_diag} (long dashed), and numerically optimized weights (short dashed). We obtain the numerically optimized weights by minimizing the unmarginalized $\fNL$ variance $(\sigma_{\fNL}^\mathrm{unmarg})^2 = 1/\cF_{\fNL}$. The bottom panels show the absolute values of the relative residuals between the analytical optimal weights and the numerical solution.
    The $x$-axes are given by the modified universality relation value $p$, the $b_1$-tilt $\gamma_{b1}$, the number density amplitude $\nbar/\nbar_\mathrm{DESI}$, and the number density tilt $\gamma_{\nbar}$. How these scanning parameters alter the bias and the number density is shown in \Figref{fig:study-inputs} with the same color scheme.
    }
    \label{fig:opt-weights-compare}
\end{figure*}

\paragraph{Number Density Amplitude:} In this case, we vary the baseline number density by a constant factor $\nbar/\nbar_\mathrm{DESI} \in [10^{-2}, 10^2]$. This covers a wide range, going from the shot-noise-dominated regime $\nbar/\nbar_\mathrm{DESI} \ll 1$ to the cosmic variance limit $\nbar/\nbar_\mathrm{DESI} \gg 1$. \\

The corresponding marginalized constraints on $\fNL$ and the gain over FKP weights are presented in the third column of \Figref{fig:bsm-gain}. As expected, $\sigma_{\fNL}$ decreases monotonically as the number density increases. However, a rather interesting observation is that the gain of optimal weights over FKP weights is largest in the shot-noise-dominated regime. This might appear counter-intuitive at first because FKP weights are inverse-variance weights, which are optimal for a redshift-independent signal with redshift-dependent variance. Na\"{\i}vely, it could be expected that FKP weights perform especially well for low signal-to-noise ratios. However, we observe exactly the opposite. In the shot noise limit, the FKP weights approach $\Omega_\mathrm{FKP} \rightarrow [\nbar(z)]^n$, which emphasizes lower redshifts and downweights higher redshifts. This significantly differs from optimal weights $\Omega_\ell \propto [\nbar(z)]^n\, \partial_{\fNL} O_\ell$, which assigns more weight to higher redshifts. Therefore, in the shot noise regime, FKP and optimal weights differ strongly in which redshift range receives emphasis. This effect saturates in the extreme shot noise limit as both weighting schemes approach their respective asymptotic shape, $\Omega_\mathrm{FKP} \rightarrow [\nbar(z)]^n$ and $\Omega_\ell \rightarrow [\nbar(z)]^n\, \partial_{\fNL} O_\ell$. \\

In contrast, in the cosmic variance limit, the FKP weights become independent of the number density, $\Omega_\mathrm{FKP} \rightarrow 1 / P^n_0 = \mathrm{const} $. While the shot noise limit ($\Omega_\mathrm{FKP} \rightarrow [\nbar(z)]^n$) essentially upweights low redshifts, the cosmic variance limit ($\Omega_\mathrm{FKP} \rightarrow \mathrm{const}.$) does not preferentially weight any redshift. As the PNG signal is strongest at high redshifts for the DESI baseline, the cosmic variance FKP weights are much closer to the shape of the optimal weights in the cosmic variance limit. Consequently, the improvement over FKP decreases.  \\

\paragraph{Number Density Tilt:}
Finally, we study how a tilt in the number density $\nbar(z)$ impacts the gain of optimal weights over FKP weights. To this end, we consider the same modification as for the linear bias, given by
\begin{align}
    \nbar(z) = \nbar_\mathrm{DESI}(z) \left(\frac{1 + z}{1 + \bar{z}} \right)^{\gnbar}, \label{eq:nbar_tilt}
\end{align}
visualized in \Figref{fig:study-inputs}. Again, $\gnbar \in [-4, 4]$ controls the tilt, and $\bar{z}$ is the pivot point at the center of the redshift bin. \\

As the PNG signal is most prominent at high redshifts, the $\fNL$ constraint tightens for number densities that are larger at higher redshifts. This holds for both FKP and optimal weights. Meanwhile, in this limit, the gain decreases toward stronger tilts, mirroring the intuition from the \textit{Number Density Amplitude} study. We expect that most of the effect is dominated by the number density beyond the pivot redshift $\bar{z}$. For $z > \bar{z}$, strongly negative tilts correspond to the shot-noise-dominated limit, while large positive values of $\gnbar$ lift the number density towards the cosmic variance limit. We find that the improvement over FKP weights is largest in the shot noise regime, and decreases towards the cosmic variance limit. We do not see a plateau for the latter case, as the number densities are still moderately small for $\gnbar=4$. \\

To summarize, this study shows that optimal weights yield considerably tighter constraints on $\fNL$ when FKP weights poorly capture the PNG signal. For shot-noise-dominated samples, this occurs when the redshift evolution of the number density $\nbar(z)$ strongly differs from the evolution of the PNG signal $\partial_{\fNL} O_\ell(z)$.

\subsection{Consistency Checks}\label{sec:consistency}
To conclude this section, in \Figref{fig:opt-weights-compare}, we compare the unmarginalized uncertainty $\sigma^\mathrm{unmarg}_{\fNL} = 1/\sqrt{\cF_{\fNL}}$ computed for multiple weighting schemes. In \Secref{sec:3-opt-weights}, we derived the weights assuming the covariance to be diagonal in multipoles. In addition, we distinguished between weights that maximize the Fisher information $\cF_{\fNL}$ in \Eqref{eq:opt_weights}, and weights that maximize the per-bin Fisher information $F_{\ell, \cT}$ in \Eqref{eq:opt-per-bin-weights}. The latter is a further approximation, neglecting the sum over the triangles. Furthermore, in \Appref{ap:bin_av_non_diag_weights}, we relaxed the assumption of the diagonal in the multipole covariance and derived the corresponding weights in \Eqref{eq_ap:opt_weight_non_diag}. We refer to these weights as $k$-bin-averaged \textit{non-diagonal} optimal weights. Finally, we compare the results with numerically obtained weights by minimizing the unmarginalized variance $(\sigma_{\fNL}^\mathrm{unmarg})^2 = 1/\cF_{\fNL}$ using SciPy's \texttt{L-BFGS-B} optimizer by providing the analytical gradient $\delta_{\Omega_\ell} \cF_{\fNL}$ given in \Eqref{eq_ap:gradient_F_nondiag} \cite{virtanen2020scipy}. We employ the per-$k$-bin optimal weights as an initial guess for the numerical optimization.\\

This comparison demonstrates the applicability of the considered approximations. In \Figref{fig:opt-weights-compare} we find excellent agreement between the $k$-bin-averaged non-diagonal optimal weights and the numerically optimized weights up to $0.005\%$. When we neglect the cross-multipole correlations in the weights, \Eqref{eq:opt_weights}, the agreement remains well within the sub-percent regime. This is expected, as most of the constraining power comes from the monopole. Finally, the per-$k$-bin optimal weights, which also neglect the cross-covariance contributions to the weights, show a deviation of strictly less than one percent, making them a viable option as well.\\

%% file: sections/conclusion.tex
\section{Conclusion} \label{sec:conclusion}

The galaxy power spectrum provides a powerful probe to constrain the amplitude of PNG perturbations $\fNL$ through the scale-dependent linear bias. Since the signal is strongest on large scales, analyses commonly employ broad redshift bins to constrain PNG. Retaining the statistical information associated with the redshift evolution of the signal requires appropriate estimators, constructed by applying optimal weights to the galaxy overdensity field. This procedure is well known for the power spectrum and has been adopted as a standard tool in local PNG analyses \cite{cagliari2023optimalconstraintsprimordialnongaussianity, Castorina_2019, chaussidon2025constrainingprimordialnongaussianitydesi, chudaykin2025reanalyzingdesidr13, Cagliari_2025}. \\

However, to exploit all the information from LSS galaxy surveys, higher-order summary statistics are required. In this paper, we derived optimal redshift weights for both the power spectrum and the bispectrum by maximizing the Fisher information of $\fNL$. To obtain analytically feasible results, we assumed the plane-parallel, distant-observer, and Gaussian covariance approximations. For the derivation and interpretation of the optimal weights, we additionally assumed that the covariance is diagonal in multipoles. The Fisher forecasts presented, however, do not rely on this additional approximation.\\

The resulting weights in \Eqref{eq:opt_weights} are given by the normalized ratio of the response to PNG and the covariance of the considered observable, each summed over the triangles $\cT$ weighted by the per-bin Fisher information $\cF_{\ell, \cT}$. These weights are therefore referred to as \textit{$k$-bin-averaged optimal weights}. The generalized expression, including multipole cross-correlations in the covariance, is presented in \Appref{ap:bin_av_non_diag_weights}. We further derived simplified weights in \Eqref{eq:opt-per-bin-weights} by maximizing the Fisher information separately for each multipole and triangle bin, which we call the \textit{per-$k$-bin optimal weights}. In this limit, the power spectrum weights recover the structure of the established optimal PNG weights. \\

To assess the improvement, we performed a series of Fisher forecasts for a DESI-like survey varying $\{ \Delta b_1, \fNL\}$ and $\{\Delta b_1, \Delta b_2, \Delta b_{\cG_2}, \fNL\}$ for the power spectrum and bispectrum, respectively, presented in \Tabref{tab:desi_baseline_results}. Relative to FKP weighting, our optimal weights reduce the marginalized uncertainty $\sigma_{\fNL}$ by $\orderedrange{\PSMperBingainOverFKP}{\PSMbinAvgainOverFKP}\%$ for the power spectrum and by $\orderedrange{\BSMbinAvgainOverFKP}{\BSMperBingainOverFKP}\%$ for the bispectrum.\\

In absolute terms, optimal weighting yields marginalized uncertainties of $\sigma_{\fNL}^P = \round{\PSMsigmafnlBinAvOptDiag}{\nroundsigma}$ for the power spectrum and $\sigma_{\fNL}^B =\round{\BSMsigmafnlPerBinOpt}{\nroundsigma} - \round{\BSMsigmafnlBinAvOptDiag}{\nroundsigma}$ for the bispectrum. Relative to the optimally weighted power spectrum, the bispectrum uncertainty is approximately $\gapPSMoptBSMopt \%$ larger when applying optimal weights, compared with $\gapPSMoptBSMfkp \%$ when using bispectrum FKP weights (\Tabref{tab:desi_baseline_results}). \\

The derived weights depend on the PNG response, driven by the biases, and the covariance. 
To assess the performance of optimal weights for different samples, we conduct a study by systematically varying the biases $\bphi$, $b_1$, and the number density $\nbar$ relative to the DESI baseline, presented in \Figsref{fig:study-inputs, fig:bsm-gain}. We find particularly large improvements in the following regimes. First, the gain is especially pronounced when the PNG signal receives both positive and negative contributions through $\bphi$, which is partially lost when employing FKP weights. Second, the gain is large when the linear bias grows strongly at high redshifts for number densities that decrease with redshift, which is the case for realistic redshift surveys. Third, we find a large gain when the covariance is shot-noise-dominated, but only a comparably small improvement in the cosmic-variance limit. \\

Finally, we compare the unmarginalized $\fNL$ constraints for the different optimal weighting schemes against numerically optimized weights in \Figref{fig:opt-weights-compare}. The diagonal covariance $k$-bin-averaged and per-$k$-bin optimal weights in \Eqsref{eq:opt_weights, eq:opt-per-bin-weights}, respectively, agree with the numerically optimized weights to within \(1\%\). The generalized $k$-bin-averaged weights that do not assume a diagonal covariance in \Eqref{eq_ap:opt_weight_non_diag} agree within $0.005 \%$ with the numerical solution, demonstrating very good agreement.\\

To conclude, our results show that optimal redshift weighting makes the bispectrum a considerably more competitive standalone probe of local PNG. The next step is to validate these forecasted gains on simulations and to apply the weights to galaxy survey data. Another promising direction is to combine optimal redshift weighting with multi-tracer techniques, which use several tracer populations to largely cancel cosmic variance \cite{Seljak_2009, McDonald_2009}. How to optimally weight the redshift evolution of each tracer in such an analysis, particularly for the bispectrum, remains an open question that we leave for future work.

%% file: appendices/appendixA.tex
\section{Analytical Covariance}
In this appendix, we derive an analytical form for the Gaussian contributions to the power spectrum and bispectrum multipole covariances in the plane-parallel approximation. \\
\subsection{Power Spectrum}\label{ap:cov_psm}
The power spectrum covariance is defined as
\begin{align}
	\mathrm{Cov}\Bigl[ &\hat{P}_\ell(k), \hat{P}_{\ell^\prime}(k^\prime) \Bigr]  \notag \\[3pt]
	&\quad = \left< \hat{P}_\ell(k) \hat{P}_{\ell^\prime}(k^\prime)\right> - \left< \hat{P}_\ell(k)\right> \left< \hat{P}_{\ell^\prime}(k^\prime)\right>  \notag \\[3pt]
    &\quad \equiv \delta_{k k^\prime} \cC^P_{\ell \ell^\prime}(k). \label{eq_ap:psm_cov_step1}
\end{align}

Substituting the estimator in \Eqref{eq:P_est} into the first term, yields
\begin{align}
	&\left< \hat{P}_\ell(k) \hat{P}_{\ell^\prime}(k^\prime) \right> \\[3pt]
	=&\ \frac{(2 \ell + 1) (2 \ell^\prime + 1)}{I^P_\ell I^P_{\ell^\prime}} \int_{\Omega_k}\! \int_{\Omega_{k^\prime}}\! \left< \tilde{F}^*(\vk) F_\ell(\vk)  \tilde{F}^*(\vk^\prime) F_{\ell^\prime}(\vk^\prime) \right> \notag \\[5pt]
	&- \delta_{0\ell^\prime}S_0 \frac{2 \ell + 1}{I^P_\ell I^P_{0}} \int_{\Omega_k}\ \langle \tilde{F}^*(\vk) F_\ell(\vk) \rangle 
	 \notag \\[5pt]
	&- \delta_{0\ell}S_0  \frac{2 \ell^\prime + 1}{I^P_{0}I^P_{\ell^\prime}} \int_{\Omega_{k^\prime}}\langle \tilde{F}^*(\vk^\prime) F_{\ell^\prime}(\vk^\prime) \rangle \notag \\[5pt]
	&+ \delta_{0\ell} \delta_{0\ell^\prime} \left(\frac{S_0}{I^P_{0} }\right)^2 ,\label{eq_qp:psm_cov_step2}
\end{align}
where we introduced the notation $\int_{\Omega_k}\! = \int\! d \Omega_k/4\pi$ for clarity. After some lines of calculation, several terms in the covariance cancel, simplifying the result significantly. \\

Using Wick's theorem, we split the ensemble average in the first line of \Eqref{eq_qp:psm_cov_step2} into three contributions. The simplest contribution is given by $\langle \tilde{F}^*(\vk) F_\ell(\vk) \rangle\ \langle \tilde{F}^*(\vk^\prime) F_{\ell^\prime}(\vk^\prime) \rangle$ as the wavevectors $\vk$ and $\vk^\prime$ separate. This term, together with all contributions arising due to the shot noise, cancels with $\langle \hat{P}_\ell(k)\rangle \langle \hat{P}_{\ell^\prime}(k^\prime)\rangle$. This leaves us with the two remaining contributions of the Wick contractions. Therefore, the covariance matrix simplifies to
\begin{align}
    \delta_{kk^\prime} \cC^P_{\ell \ell^\prime}(k) &= \frac{(2 \ell + 1) (2 \ell^\prime + 1)}{I^P_\ell I^P_{\ell^\prime}} \notag \\
    &\quad \times \int_{\Omega_k}\! \int_{\Omega_{k^\prime}}\!   \Bigl[ \left< \tilde{F}^*(\vk) \tilde{F}^*(\vk^\prime)\right> \left<   F_\ell(\vk) F_{\ell^\prime}(\vk^\prime) \right>  \notag \\[5pt]
	&\qquad+ \left< \tilde{F}^*(\vk) F_{\ell^\prime}(\vk^\prime)\right> \left<   \tilde{F}^*(\vk^\prime ) F_{\ell}(\vk) \right>  \Bigr].
\end{align}
Substituting the definition for $\tilde{F}$ and $F_\ell$ in \Eqsref{eq:F_tilde, eq:Fell}, the two remaining contractions yield
\begin{align}
	&\qquad \left< \tilde{F}^*(\vk) \tilde{F}^*(\vk^\prime)\right> \left< F_\ell(\vk) F_{\ell^\prime}(\vk^\prime) \right> \notag \\[3pt]
    &\quad + \left< \tilde{F}^*(\vk) F_{\ell^\prime}(\vk^\prime)\right> \left<   \tilde{F}^*(\vk^\prime ) F_{\ell}(\vk) \right>\notag \\[6pt]
	&= (2\pi)^3 \left[ \delta_D(\vk + \vk^\prime) + \delta_D(\vk - \vk^\prime)\right] \cL_\ell(\mu) \cL_{\ell^\prime}(\mu) \notag \\
	&\quad \times \int\! d^3\vx\ \Omega_\ell(z) \Omega_{\ell^\prime}(z)\,   \left[ P_g(\vk, z) + \frac{1}{\nbar(z)}\right]^2
\end{align}
Notably, the two Wick contractions yield the same result up to a different sign in the Dirac-$\delta_D$ function. However, since we only consider even multipoles, we can flip the sign, and the angular part of $\delta_D(\vk - \vk^\prime) = k^{-2} \delta_D(k-k^\prime) \delta_D(\Omega_k - \Omega_{k^\prime})$ cancels against one of the integrals $\int_{\Omega_k}$. Moreover, to obtain the discretized covariance, we take the limit of a finite bin size $dk$ such that $\delta_D(k-k^\prime) \rightarrow dk^{-1}\, \delta_{k k^\prime}$.\\

Finally, we are left with
\begin{align}
	\cC^P_{\ell \ell^\prime}(k) =&\  2\lambda_k\, \frac{(2 \ell + 1) (2 \ell^\prime + 1)}{I^P_\ell I^P_{\ell^\prime}} \int\! d^3\vx\ \Omega_\ell(z) \Omega_{\ell^\prime}(z) \notag \\
    &\times \int_{\Omega_k}\! \left[ P_g(k, \mu,  z) + \frac{1}{\nbar(z)}\right]^2 \cL_\ell(\mu) \cL_{\ell^\prime}(\mu),
\end{align}
where $\lambda_k = (2\pi)^3/4\pi k^2dk$.

\subsection{Bispectrum}\label{ap:cov_bsm}
To derive the bispectrum covariance, we follow a similar approach under the same approximations, neglecting all non-Gaussian terms and using the plane-parallel approximation throughout. Additionally, since the bispectrum is invariant under permutations of $k_1$, $k_2$, and $k_3$, we restrict ourselves to ordered triangles $k_1 \geq k_2 \geq k_3$, without loss of generality.\\ 

The bispectrum covariance is defined as
\begin{align}
	\mathrm{Cov}\Bigl[ &\Bhat_\ell(\cT), \Bhat_{\ell^\prime}(\cT^\prime)\Bigr] \notag\\[5pt]
	&= \left< \Bhat_\ell(\cT) \Bhat_{\ell^\prime}(\cT^\prime) \right> - \left< \Bhat_\ell(\cT)\right> \left< \Bhat_{\ell^\prime}(\cT^\prime)\right> \notag \\[3pt]
    &\equiv \delta_{\cT \cT^\prime}\, \cC^B_{\ell \ell^\prime}(\cT). \label{eq:def_B_cov}
\end{align}
The second term in this equation $\langle \Bhat_\ell(\cT) \rangle$ is non-Gaussian and is therefore neglected. Moreover, unlike the power spectrum, the bispectrum estimator does not subtract shot noise.\\ 

As the equations in this derivation tend to be fairly long, we introduce some notation to maintain clarity. The integrals over the Euler angles are abbreviated by
\begin{align}
    \int_R \equiv \int\! \!\frac{d \Omega_1}{4 \pi}\! \int \!\frac{d\phi_{12}}{2\pi},
\end{align}
where the letter $R$ is used since the measure is invariant under rotations. Moreover, we refer to the density fields in Fourier space by
\begin{alignat}{3}
    F_1 &\equiv F_\ell(\vk_1), \quad & \quad F_4 &\equiv F_{\ell^\prime}(\vk_1^\prime), \\[2pt]
    F_2 &\equiv \tilde{F}(\vk_2), \quad & \quad  F_5 &\equiv \tilde{F}(\vk_2^\prime), \\[2pt]
    F_3 &\equiv \tilde{F}(\vk_3), \quad & \quad  F_6 &\equiv \tilde{F}(\vk_3^\prime).
\end{alignat}
This notation should not be confused with the notation used in \Eqref{eq:FFF_mean}. \\

Substituting the bispectrum estimator \Eqref{eq:B_est} we obtain the six-point function $\langle F_1 F_2 F_3 F_4 F_5 F_6 \rangle$. Applying Wick's theorem yields 15 contributions in total, of which nine vanish. For any of these vanishing contributions, there is one contraction between two ingoing fields $F_i$ with $i \in \{ 1, 2, 3\}$ and between two outgoing fields $F_j $ with $j \in \{ 4, 5, 6\}$. The third contraction is within one ingoing and one outgoing field, e.g., $\langle F_1 F_2 \rangle \langle F_3 F_4 \rangle \langle F_5 F_6 \rangle$. Intuitively, each vertex yields a momentum-conserving Dirac-$\delta_D$ function. Then $\langle F_1 F_2 \rangle \propto \delta_D(\vk_1 + \vk_2) = \delta_D(\vk_3)$, which corresponds to an infinitely long wavelength, which is unphysical. Therefore, this term cannot contribute to the covariance. \\

On the other hand, the six non-vanishing contributions are given by contractions in which each ingoing field pairs with one outgoing field, e.g. $\langle F_1 F_4 \rangle \langle F_2 F_5 \rangle \langle F_3 F_6 \rangle$. As in the power spectrum case, these six contributions yield similar results in the plane-parallel approximation. For illustrative purposes, we focus on $\langle F_1 F_4 \rangle \langle F_2 F_5 \rangle \langle F_3 F_6 \rangle$, which is given by
\begin{align}
    \langle F_1 F_4 \rangle& \langle F_2 F_5 \rangle \langle F_3 F_6 \rangle \notag \\[3pt]
    &= (2\pi)^6 \delta_D(\vk_1 + \vk_4) \delta_D(\vk_2 + \vk_5)  \cL_\ell(\mu_1)  \cL_{\ell^\prime}(\mu_1) \notag \\
    &\quad  \times (-1)^{\ell^\prime} \int \! d^3 \vx\ \Omega_\ell(z)\Omega_{\ell^\prime}(z) \notag \\
    &\qquad \qquad \quad \times \left[ P_g(\vk_1, z) + \frac{1}{\nbar(z)}\right] \notag \\
	&\qquad \qquad \quad \times \left[ P_g(\vk_2, z) + \frac{1}{\nbar(z)}\right] \notag \\
	&\qquad \qquad \quad \times \left[ P_g(\vk_3, z) + \frac{1}{\nbar(z)}\right]. \label{eq:B142536}
\end{align}
Note that the Dirac-$\delta_D$ functions imply $\vk_1 = -\vk_4$ and $\vk_2 = -\vk_5$, and of course $\vk_3 = -\vk_6$ due to triangle closure. However, since only even multipoles contribute, the sign does not matter. \\

Performing the angle integration over $\int_R$ is more involved than for the power spectrum. To illustrate how these are performed, we consider
\begin{align}
	D &\equiv \int\! \frac{d \Omega_1}{4 \pi}\! \int\! \frac{d\phi_{12}}{2 \pi}\! \int\! \frac{d \Omega_1^\prime}{4 \pi}\! \int\! \frac{d\phi_{12}^\prime}{2 \pi}\ \notag \\[3pt]
    &\quad \times \delta_D(\vk_1 + \vk_4) \delta_D(\vk_2 + \vk_5)\ f(\vk_1, \vk_2, \nhat),
\end{align}
where $\nhat$ is the fixed line-of-sight vector. To evaluate this integral, we choose the coordinate system such that $\hat{\mathbf{k}}_4$ aligns with the $z$-axis of the coordinate system in which we define the primed Euler angles. We split up the $\delta_D$-functions into radial and angular parts $\delta_D(\vk_1 + \vk_4) = k_1^{-2}\, \delta_D(k_1 - k_4)\,\delta_D(\hat{\vk}_1 + \hat{\vk}_4)$. The angular part of the $\delta_D$-function gets eaten by the first integral over $d\Omega_1^\prime$. In this coordinate system, $\hat{\vk}_5$ is characterized by the polar angle $\theta_{5}$ given by $\cos \theta_{5} = \hat{\vk}_4 \cdot \hat{\vk}_5 \equiv \mu_{45}= (k_6^2 - k_4^2 - k_5^2)/2k_4 k_5$ and the azimuthal angle $\phi_5 = \phi_{12}^\prime$. Therefore, we can also perform the $\phi_{12}^\prime$ integration and end up with
\begin{align}
	D &= \frac{\delta_D(k_1 - k_4) \delta_D(k_2 - k_5) \delta_D(\mu_{12} - \mu_{45})}{8\pi^2 \, k_1^2 k_2^2}  \notag \\
    &\quad \times \int\! \frac{d \Omega_1}{4 \pi}\!  \int\! \frac{d\phi_{12}}{2 \pi}\ f(\vk_1, \vk_2, \nhat) .
\end{align}
This can be simplified by using
\begin{equation}
	\delta_D(\mu_{12} - \mu_{45}) = \frac{k_4 k_5}{k_6} \delta_D(k_3 - k_6).
\end{equation}
Furthermore, due to axial symmetry, we can integrate over $d\phi_1$, which is contained in $d\Omega_1 = d\mu_1\, d\phi_1$. Therefore, we finally obtain
\begin{align}
	D
	&=\frac{\delta_D(k_1 - k_4) \delta_D(k_2 - k_5) \delta_D(k_3 - k_6)}{8\pi^2 k_1 k_2 k_3} \notag \\
    &\quad \times \int\! \frac{d \mu_1}{2}\int\! \frac{d \phi_{12}}{2 \pi}\ f(\vk_1, \vk_2, \nhat).
\end{align}
To obtain the discretized bispectrum covariance, we take the limit $\delta_D(k_i-k_j) = dk^{-1}\,\delta_{k_i k_j}$.\\

Putting all the calculations above together, we obtain the following contribution to the covariance
\begin{widetext}
\begin{align}
\mathrm{Cov}\left[\Bhat_\ell,\Bhat_{\ell^\prime}\right]^{142536} =&\ \delta_{\cT\cT^\prime} 
	\frac{1}{I^B_\ell I^B_{\ell^\prime}} \int\! d^3\vx\ \Omell(z) \Omega_{\ell^\prime}(z) C^{142536}_{\ell \ell^\prime}(\cT, z),\\[8pt]
	C^{142536}_{\ell \ell^\prime}(\cT, z) \equiv&\
	(-1)^{\ell^\prime} (2\ell + 1)(2\ell^\prime + 1)\lambda_\cT\, \notag \\[3pt]
    & \quad \times \int\! \frac{d \mu_1}{2}\int\! \frac{d \phi_{12}}{2 \pi}\ \Biggl\{ \cL_\ell(\mu_1) \cL_{\ell^\prime}(\mu_1) \notag \\
    & \qquad \qquad \qquad \qquad \quad \times  \left[ P_g(\vk_1, z) + \frac{1}{\nbar(z)}\right] \left[ P_g(\vk_2, z)+ \frac{1}{\nbar(z)}\right] \left[ P_g(\vk_3, z)+ \frac{1}{\nbar(z)}\right] \Biggr\},
\end{align}
\end{widetext}
where we used the shorthand notation $\delta_{\cT \cT^\prime} = \delta_{k_1 k_4} \delta_{k_2 k_5} \delta_{k_3 k_6}$ for the triangle Kronecker-$\delta$. Moreover, we introduce the prefactor $\lambda_\cT = (2\pi)^6/8\pi^2 k_1 k_2 k_3 dk^3$ contributing to the mode counting.\\

\begin{table}[b]
  \centering
  \begin{tabular}{cc}
  	\toprule
  	Wick contraction & $\ $ Legendre contribution \\
    \midrule
    $14, 25, 36$ & $\cL_\ell(\mu_1)\, \cL_{\ell^\prime}(-\mu_1)$ \\
	$14, 26, 35$ & $\cL_\ell(\mu_1)\, \cL_{\ell^\prime}(-\mu_1)$ \\
	$15, 24, 36$ & $\cL_\ell(\mu_1)\, \cL_{\ell^\prime}(-\mu_2)$ \\
    $16, 24, 35$ & $\cL_\ell(\mu_1)\, \cL_{\ell^\prime}(-\mu_2)$ \\
	$15, 26, 34$ & $\cL_\ell(\mu_1)\, \cL_{\ell^\prime}(-\mu_3)$ \\
	$16, 25, 34$ & $\cL_\ell(\mu_1)\, \cL_{\ell^\prime}(-\mu_3)$ \\
    \bottomrule
  \end{tabular}
  \caption{List of Wick contractions contributing to the Gaussian bispectrum covariance in the plane-parallel approximation. \textit{Wick contractions} refer to the external legs; e.g., $14, 25, 36$ yields $\delta_{k_1 k_4} \delta_{k_2 k_5} \delta_{k_3 k_6}$. Bispectrum multipoles are defined with respect to the first leg, and the primed angles (e.g., $\mu_1^\prime=\mu_4$) are expressed in terms of the unprimed ones using the contraction constraints. Thus, the \textit{Legendre contribution} column lists Legendre pairs corresponding to each contraction.} 
  \label{tab:wick-contractions}
\end{table}
Five additional contributions to the bispectrum covariance come from the Wick contractions listed in \Tabref{tab:wick-contractions}. Each set of contractions yields a different Dirac-$\delta_D$ function in the continuous case, or Kronecker-$\delta$ in the discrete case. Other than that, the form of \Eqref{eq:B142536} remains unchanged.\\

\begin{table}[b]
  \centering
  \begin{tabular}{lcccc}
    \toprule
    triangle shape & constraint & $s_1$ & $s_2$ & $s_3$\\
    \midrule
	equilateral 			& $k_1 = k_2 = k_3$ 		& $2$ & $2$ & $2$ \\
	isosceles I (squeezed) 	& $k_1 = k_2 > k_3$ 		& $1$ & $1$ & $0$ \\
	isosceles II (folded) 	& $k_1 > k_2 = k_3$ 		& $2$ & $0$ & $0$ \\
	scalene (general) 		& $k_1 > k_2 > k_3$ 		& $1$ & $0$ & $0$ \\
    \bottomrule
  \end{tabular}
  \caption{Symmetry factors $s_1$, $s_2$, and $s_3$ for different triangle shapes.}
  \label{tab_ap:sym_factors}
\end{table}
In the following, we discuss how the distinct triangle shapes contribute. Since we only consider ordered triangles $k_1\geq k_2 \geq k_3$, some Wick contractions only contribute for specific shapes, accounted for by symmetry factors in \Tabref{tab_ap:sym_factors}. For the \textbf{equilateral} case, all Wick contractions yield the same triangle constraint, while we have three different Legendre contributions. Therefore, the symmetry factors are given by $s_1 = s_2 = s_3 = 2$.
For \textbf{isosceles} triangles, we distinguish between two different types. Squeezed triangles only contribute through the Wick contractions $14, 25, 36$ and $15, 24, 36$. Hence, the symmetry factor is given by $s_1 = s_2 = 1,\ s_3 = 0$.
On the other hand, folded triangles contribute with $14, 25, 36$ and $14, 26, 35$, yielding $s_1 = 2,\ s_2 = s_3 = 0$.
Finally, for scalene (general) triangles, only one of the Wick contractions is non-zero such that the symmetry factors are given by $s_1 = 1,\, s_2 = s_3 = 0$.\\

Thus, the Gaussian bispectrum covariance on the light cone reads
\begin{widetext}
\begin{align}
	\cC^B_{\ell \ell^\prime}(\cT)
	=&\ 
	\frac{1}
	        {I^B_\ell I^B_{\ell^\prime}} 
	\int\! d^3\vx\ \Omell^B(z) \Omega^B_{\ell^\prime}(z) C^B_{\ell \ell^\prime}(\cT, z),\\[8pt]
	C^B_{\ell \ell^\prime}(\cT, z)
	=&\
    (-1)^{\ell^\prime} (2\ell + 1) (2\ell^\prime + 1) \lambda_\cT \notag \\[3pt]
	& \quad \times \int_{-1}^{1}\! \frac{d\mu_1}{2} \int_0^{2\pi}\! \frac{d\phi_{12}}{2\pi}\ 
    \Biggl\{
	\left[ 
	   s_1\, \cL_\ell(\mu_1) \cL_{\ell^\prime}(\mu_1)
	+ s_2\, \cL_\ell(\mu_1) \cL_{\ell^\prime}(\mu_2)
	+ s_3\, \cL_\ell(\mu_1) \cL_{\ell^\prime}(\mu_3) 
	\right]  \notag \\
	&\qquad \qquad  \qquad \qquad \qquad  \times
    \left[ P_g(\vk_1, z) + \frac{1}{\nbar(z)}\right] 
	  \left[ P_g(\vk_2, z) + \frac{1}{\nbar(z)}\right] 
	\left[ P_g(\vk_3, z) + \frac{1}{\nbar(z)}\right] \Biggr\}.\label{eq_ap:bsm_cov}
\end{align}
\end{widetext}

%% file: appendices/appendixB.tex
\section{Beyond Diagonal Covariance Weights} \label{ap:bin_av_non_diag_weights}
In this appendix, we generalize the $k$-bin-averaged optimal weights in \Eqref{eq:opt_weights} by relaxing the assumption of a diagonal covariance in multipoles. We obtain an implicit solution; however, we do not generalize the convergence proof presented in \Appref{ap:iterative-opt-weights-proof}. \\

For a covariance matrix that is non-diagonal in multipoles, the PNG Fisher information reads
\begin{align}
    \cF_{\fNL} 
    &= \sum_{\ell, \ell^\prime, \cT} \left( \partial_{\fNL} \cO_{\ell} \right) \left( \cC^{-1}\right)_{\ell \ell^\prime} \left( \partial_{\fNL} \cO_{\ell^\prime} \right), \notag \\
    &= \sum_{\ell, \cT} \left( \partial_{\fNL} \cO_{\ell} \right) c_{\ell},
\end{align}
where we defined the auxiliary variable
\begin{align}
    c_{\ell} \equiv \sum_{\ell^\prime} \left( \cC^{-1}\right)_{\ell \ell^\prime} \left( \partial_{\fNL} \cO_{\ell^\prime} \right).
\end{align}
Following the procedure of \Secref{sec:3-opt-weights}, optimal weights are obtained by solving
\begin{align}
    0 
    &= \delta_{\Omega_\ell} \cF_{\fNL} \notag \\
    &= 2 \frac{dV}{dz} \sum_\cT \left(\partial_{\fNL} O_\ell - \sum_{\ell^\prime} \Omega_{\ell^\prime} C_{\ell \ell^\prime} c_{\ell^\prime}  \right) c_\ell. \label{eq_ap:gradient_F_nondiag}
\end{align}
Finally, introducing $D_\ell(z) \equiv \sum_{\cT}(\partial_{\fNL} O_\ell) c_\ell$ and $K_{\ell \ell^\prime}(z) \equiv \sum_{\cT} C_{\ell \ell^\prime} c_{\ell^\prime} c_\ell$, we can simply invert this equation to obtain the optimal weights
\begin{align}
\boxed{
    \Omega_\ell(z) = \sum_{\ell^\prime} \left[K^{-1}(z)\right]_{\ell \ell^\prime} D_{\ell^\prime}(z). \label{eq_ap:opt_weight_non_diag}
}
\end{align}

In \Figref{fig:opt-weights-compare}, we present the Fisher analysis results for the DESI setup presented in \Secref{sec:4-fisher} for the unmarginalized uncertainty $\sigma^\mathrm{unmarg}_{\fNL} = 1/\sqrt{\cF_{\fNL}}$ using the optimal weights in \Eqsref{eq:opt_weights, eq:opt-per-bin-weights, eq_ap:opt_weight_non_diag}. We find only per-mille-level deviations when using a diagonal covariance to derive the weights. This demonstrates the validity of this approximation. We note that in either case, the Fisher information is computed using the full non-diagonal covariance.

%% file: appendices/appendixC.tex
\section{Convergence of Fisher Information under Fixed-Point Iteration}\label{ap:iterative-opt-weights-proof}
In this appendix, we prove the convergence of the Fisher information under the fixed-point iteration in \Eqref{eq:opt_weights} in two steps. First, we show that the Fisher information is bounded from above with respect to the weights, and then we demonstrate that the Fisher information never decreases at any iteration step. Throughout, we omit explicit redshift and triangle dependence to avoid clutter. We adopt the same notation as outlined in \Secref{sec:3-opt-weights}. \\

To obtain the upper bound on the Fisher information, we introduce two functions
\begin{align}
    f_\ell &\equiv \Omega_\ell \sqrt{C_{\ell \ell}}, \\[5pt]
    g_\ell &\equiv \frac{\partial_{\fNL} O_\ell}{\sqrt{C_{\ell \ell}}}.
\end{align}
Then, the Cauchy-Schwarz inequality for square-integrable functions reads
\begin{align}
    \left( \int\! d^3 \vx\ f_\ell g_\ell \right)^2 &\leq \left( \int\! d^3 \vx\  f^2_\ell \right) \left( \int\! d^3 \vx\ g^2_\ell \right), \\
    \Leftrightarrow\ F_{\ell, \cT} &\leq \int\! d^3\vx\ \frac{\left( \partial_{\fNL} O_\ell\right)^2}{C_{\ell \ell}},
\end{align}
where we used the per-bin Fisher information $F_{\ell, \cT}$, defined in \Eqref{eq:per-bin-Fisher}. Therefore, we find that $F_{\ell, \cT}$ is bounded from above, which directly implies that the total Fisher information $\cF_{\fNL} = \sum_{\ell, \cT} F_{\ell, \cT}$ is also bounded. Furthermore, we note that the per-$k$-bin optimal weights, in \Eqref{eq:opt-per-bin-weights}, saturate this bound
\begin{align}
    F_{\ell, \cT} \left[ \Omega^\mathrm{per-bin}_{\ell, \cT}\right] = \int\! d^3\vx\ \frac{\left( \partial_{\fNL} O_\ell\right)^2}{C_{\ell \ell}},
\end{align}
providing the most efficient compression of information of the redshift evolution.\\

Next, we turn to the second part of the proof, which shows that the Fisher information does not decrease at any step of the fixed-point iteration. To maintain conciseness and clarity, we introduce some auxiliary variables. We define the response-covariance ratio
\begin{align}
    R_{\ell, \cT}[\Omega_\ell] \equiv \frac{\partial_{\fNL} \cO_\ell[\Omega_\ell]}{\cC_{\ell \ell} [\Omega_\ell]},
\end{align}
which is a functional of the weights $\Omega_\ell(z)$. Additionally, we introduce
\begin{align}
    D_\ell\left[\Omega_\ell^{(n)} \right] &\equiv \sum_\cT R_{\ell, \cT} \left[\Omega_\ell^{(n)} \right] \left(\partial_{\fNL} O_\ell \right)  \label{eq_ap:def_S}\\[5pt]
    N_\ell\left[\Omega_\ell^{(n)} \right] &\equiv \sum_\cT R^2_{\ell, \cT}\left[\Omega_\ell^{(n)} \right] C_{\ell \ell}, \label{eq_ap:def_N}
\end{align}
where $D_\ell$ refers to \textit{signal} and $N_\ell$ to \textit{noise}. With these definitions, we rewrite the fixed-point map $\Psi$ in \Eqref{eq:opt_weights} as
\begin{align}
    \Omega^{(n+1)}_\ell(z) = \Psi\left[\Omega_\ell^{(n)}\right] = \frac{D_\ell\left[\Omega_\ell^{(n)} \right]}{N_\ell\left[\Omega_\ell^{(n)} \right]}.
\end{align}

Due to positivity of the covariance $\cC_{\ell \ell}$, the following inequality holds for two arbitrary weights $\tilde{\Omega}_\ell$ and $\Omega_\ell$
\begin{align}
    \frac{\left( \partial_{\fNL} \cO_\ell[\tilde{\Omega}_\ell] - R_{\ell, \cT} \left[\Omega_\ell \right] \cC_{\ell \ell}[\tilde{\Omega}_\ell]\right)^2}{\cC_{\ell \ell}[\tilde{\Omega}_\ell]} &\geq 0,
\end{align}
with equality for $\tilde{\Omega}_\ell = \Omega_\ell$. \\

The goal of the following steps is to use this inequality to show $\cF_{\fNL}^{(n+1)} - \cF_{\fNL}^{(n)} \geq 0$. To this end, we rewrite the inequality as
\begin{align}
    F_{\ell}[\tilde{\Omega}_\ell] 
    &\equiv \sum_\cT\ \frac{\left( \partial_{\fNL} \cO_\ell[\tilde{\Omega}_\ell] \right)^2}{\cC_{\ell \ell}[\tilde{\Omega}_\ell]} \\[8pt]
    &\geq \sum_\cT\ \Bigr\{2 R_{\ell, \cT}\! \left[\Omega_\ell \right]\, \left( \partial_{\fNL} \cO_\ell[\tilde{\Omega}_\ell] \right) \notag \\[3pt]
    &\quad - R^2_{\ell, \cT}\! \left[\Omega_\ell \right]\, \cC_{\ell \ell}\! \left[ \tilde{\Omega}_\ell\right] \Bigl\} \notag \\[5pt]
    & \equiv Q[\tilde{\Omega}_\ell | {\Omega}_\ell]. \label{eq_ap:def_Q}
\end{align}
Here, $F_{\ell}$ is the per-multipole Fisher information of PNG, such that $\cF_{\fNL} = \sum_\ell F_{\ell}$. Again, equality holds for $\tilde{\Omega}_\ell = {\Omega}_\ell$. Thus, it directly follows that
\begin{align}
    F_\ell[\tilde{\Omega}_\ell] - F_\ell[{\Omega}_\ell] \geq Q[\tilde{\Omega}_\ell | {\Omega}_\ell] - Q[{\Omega}_\ell | {\Omega}_\ell].
\end{align}

Finally, the last step of this proof is to show that $Q[{\Omega}^{(n+1)}_\ell | {\Omega}^{(n)}_\ell] - Q[{\Omega}^{(n)}_\ell | {\Omega}^{(n)}_\ell] \geq 0$, which implies that the Fisher information is non-decreasing. To achieve this, we manipulate the expression $Q[\tilde{\Omega}_\ell | {\Omega}_\ell]$ in \Eqref{eq_ap:def_Q}. Substituting the weighted response and covariance in \Eqsref{eq:O_weighted, eq:cov_weighted}, respectively, together with the definitions in \Eqsref{eq_ap:def_S, eq_ap:def_N}, yields
\begin{align}
    Q[\tilde{\Omega}_\ell | {\Omega}_\ell]
    &= \int \! d^3\vx\ \Bigl\{ 2\,\tilde{\Omega}_\ell D_\ell\left[ \Omega_\ell \right] - \tilde{\Omega}^2_\ell N_\ell\left[ \Omega_\ell \right] \Bigr\} \notag \\
    &= \int \! d^3\vx\ N_\ell\left[\Omega_\ell \right] \left(2\,\tilde{\Omega}_\ell \Psi[{\Omega}_\ell] - \tilde{\Omega}^2_\ell\right),
\end{align}
where we used the definition of the fixed-point map $\Psi$ in the second step. Thus, we obtain
\begin{align}
    &Q\left[{\Omega}^{(n+1)}_\ell | {\Omega}^{(n)}_\ell \right] - Q\left[{\Omega}^{(n)}_\ell | {\Omega}^{(n)}_\ell \right] \notag \\[5pt]
    &= \int \! d^3\vx\ N_\ell\left[ \Omega_\ell^{(n)} \right] \left({\Omega}^{(n+1)}_\ell - {\Omega}^{(n)}_\ell  \right)^2 \notag \\[5pt]
    &\geq 0. \label{eq_ap:Q_diff}
\end{align}

We conclude, summing over the multipoles, that 
\begin{align}
    \cF_{\fNL}^{(n+1)} - \cF_{\fNL}^{(n)} \geq 0,
\end{align}
implying that the Fisher information does not decrease at any step under the map $\Psi[\Omega_\ell]$. Therefore, the Fisher information converges. However, we note that this does not prove that the Fisher information $\cF_{\fNL}$ approaches the global maximum.